\documentclass[aps,prfluids,preprint,superscriptaddress,longbibliography]{revtex4-2}

\usepackage{graphicx}
\usepackage{epstopdf}
\usepackage{dcolumn}
\usepackage{amsmath}
\usepackage{xcolor}
\usepackage{bm}

\usepackage [latin1]{inputenc}
\begin{document}

\preprint{APS/123-QED}

\title{\textbf{The equilibrium shapes of drops on weakly curved fibers} 
}%

\author{Katie Wu}%
\thanks{These authors contributed equally to this work.}
\affiliation{Department of Mechanical and Aerospace Engineering, Princeton University, Princeton, NJ 08544, USA}
\author{J. Pedro de Souza}
\thanks{These authors contributed equally to this work.}
\affiliation{Omenn-Darling Bioengineering Institute, Princeton University, Princeton, NJ 08544, USA}
\author{Sanjay Kumar Keshava}%
\affiliation{Department of Physics, Princeton University, Princeton, NJ, 08544, USA}
\author{Hemish Thakkar}
\affiliation{Department of Mechanical and Aerospace Engineering, Princeton University, Princeton, NJ 08544, USA}
\author{Joshua Shaevitz}%
\affiliation{Department of Physics, Princeton University, Princeton, NJ, 08544, USA}
\affiliation{Lewis-Sigler Institute for Integrative Genomics, Princeton University, Princeton, NJ 08544, USA}
\author{Sabine Petry}%
\affiliation{Department of Molecular Biology, Princeton University, Princeton, NJ 08544, USA}
\author{Howard A. Stone}
\affiliation{Department of Mechanical and Aerospace Engineering, Princeton University, Princeton, NJ 08544, USA}
 \email{Contact author: hastone@princeton.edu}

\date{\today}

\begin{abstract}
The wetting of drops on curved fibers occurs broadly in natural and engineered systems from dew drops on plants to synthetic fog harvesters for water capture, and even within cells where condensed phases of proteins interact with flexible biological filaments. The slight curve in the fiber breaks the drop symmetry about the fiber axis, leading to changes in the fluid distribution around the fiber and the shape of the contact line. In this work, we investigate the equilibrium shape and energetics of drops in a barrel configuration on weakly curved fibers. Making use of the disparate length scales of the large radius of curvature relative to the small fiber radius and drop size, we perform a perturbation analysis to predict the shape of the drop up to second order in the curvature. We validate the perturbation analysis predictions via finite-element simulations of the free interface shape as well as experiments involving oil drops on thin wires. Generally, the analysis shows that the drop is deflected toward the center of the radius of curvature of the fiber, with a favorable (negative) surface energy change associated with the fiber curvature for stable barrel drops.
The curvature effect is captured to a large degree by a simple expression involving only one mode in the poloidal angle about the fiber axis. The results of this study may be useful in problems involving passive liquid transport on curved fibers, elastocapillary deformation of fibers, fiber coating, and heat or mass transfer on fibers. 
\end{abstract}

\maketitle


\section{Introduction}
The proper functioning of various natural and man-made materials, e.g., air filters \cite{contal_clogging_2004}, self-cleaning plant leaves \cite{NeinhuisCharacterization1997,BarthlottPurity1997}, textiles \cite{dupratMoistureTextiles2022}, bird feathers \cite{DupratWetting2012}, and engineered nanoscale devices \cite{PokroySelf2009,TanakaMechanism1993}, is contingent on the passive manipulation of liquids--- how they are condensed, wicked, repelled, distributed, and transported--- on solid surfaces and filamentous or fibrous networks. At small length scales below the capillary length ($\sim$3 mm for air-water), the equilibrium configuration of drops on fibers is governed by capillary forces. Various fibrous structures have been adapted or engineered to take advantage of capillarity, from desert moss \cite{pan2016upside} to man-made fog harvesters \cite{park_optimal_2013, yuFogHarvestingDevices2022,kennedyBioInspiredFogHarvesting2024}. Notably, the same fiber wetting phenomena occur within cells, where drops of condensed phases of biomolecules interact with and apply capillary forces upon biological filaments~\cite{gouveia2022capillary}.

In practice, perfectly straight fibers are rare, and most fibers either have intrinsic curvature or are curved as a result of bending due to applied stresses, possibly including elastocapillary bending due to stresses exerted by a liquid drop itself \cite{liuElastocapillarityReview2012,bicoElastocapillarityWhenSurface2018,dupratElastocapillarity}. However, the curvature of the fiber breaks the azimuthal symmetry, leading to complex drop shapes and energetics, neither of which are well understood. Therefore, in this study, we focus on the equilibrium state of a drop on a weakly curved fiber, which will have broad relevance to both naturally occurring and engineered fibrous structures.

\begin{figure*}[t]
    \centering
\includegraphics[width=1\linewidth]{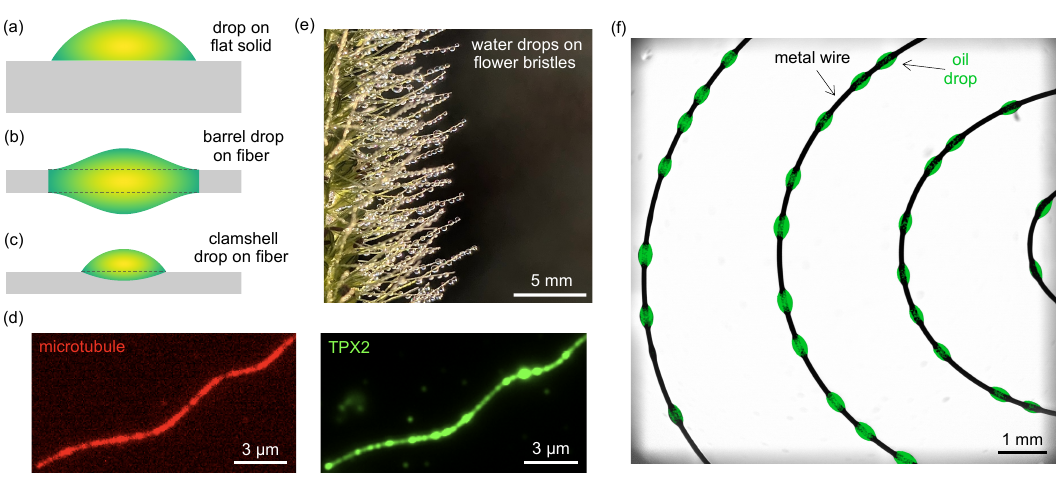}
    \caption{Wetting of drops on various substrates and examples of drops on weakly curved fibers. Comparison of drop on (a) a flat solid substrate, (b) a fiber substrate in a barrel configuration, and (c) on a fiber substrate in a clamshell configuration. In each case, the morphology relates to the substrate shape and the relative volume of the drop. Fiber curvature effects may occur on nanometre scale fibers as in (d) or on millimeter scale fibers as in (e). (d) Total Internal Reflection Fluorescence (TIRF) microscopy image of the wetting of 25 nm diameter microtubules (red) by the condensed phase of the liquid-like microtubule-associated protein, TPX2 (green) (see Appendix I for details). (e) The wetting of the bristles of a fountain grass flower by water drops (credit: authors). (f) Stainless steel wire (black) of various radii of curvature wetted by fluoroscent oil drops (green) (see Experimental Setup for details).}
    \label{fig:examples}
\end{figure*}

Equilibrium configurations of a fluid interface correspond to stationary points of the free energy. Because the shape of an interface evolves to lower its free energy, only equilibria that are local minima are stable; other equilibria are unstable to small perturbations. Geometry can influence the stability of certain configurations. A small volume of perfectly wetting liquid will spread continuously on a flat surface; however, when deposited on a thin cylindrical fiber, it will form a drop of finite length \cite{degennesCapillarityWettingPhenomena2004}. A uniform thin film on a fiber, such as those created in coating processes
\cite{quereFLUIDCOATINGFIBER1999a,deryaginTheoryDepositionViscous1963}, breaks up into drops due to the Rayleigh-Plateau instability. The preferred configurations of the resulting drops depend on their volume, the equilibrium contact angle between the liquid and solid, and the geometry of the solid, e.g., the fiber radius \cite{weiss_wetting_2006}. The axisymmetric barrel configuration for a drop on a straight cylindrical fiber becomes unstable as the drop volume is decreased or the contact angle is increased, at which point the asymmetric clam-shell configuration is preferred \cite{mchaleShapeStabilitySmall2001,mchaleGlobalGeometryEquilibrium2002,carrollEquilibriumConformationsLiquid1986,carrollAccurateMeasurementContact1976}, Fig. \ref{fig:examples}(a-c). 
A similar morphological transition is observed in the system of a liquid drop suspended by two parallel fibers, which will either form a compact shape surrounding both fibers or spread into a thin liquid column between the fibers depending on the fiber spacing, among other parameters \cite{protiereWettingTwoParallel2013,dupratElastocapillarity,bedarkarWettingLiquidDroplets2010,wuDropletsWettingFilament2010,DupratWetting2012}. These distinct shapes may also be influenced by other broken symmetries in the system, including curvature along the fiber axis.

The principle of energy minimization also influences drop shape and localization on surfaces with non-uniform chemical properties or curvature gradients. Spatial variations in wettability or substrate geometry can localize drops and influence drop morphologies. For example, wettability gradients lead to reduced energy when drops localize to regions in which they have lower contact angle ~\cite{brochard_motions_1989,chaudhuryHowMakeWater1992}; and mean curvature gradients on conical fibers~\cite{lorenceauDropsConicalWire2004,mccarthy_dynamics_2019,lv_substrate_2014,galatola_spontaneous_2018,chan_directional_2020}, tapered tubes~\cite{renvoise_drop_2009}, and hollow wedges~\cite{reyssat_drops_2014, WeislogelQuasisteady2011} possess energetic minima dependent on geometric features. In a range of biological organisms, hierarchical structures make use of gradients in wettability, curvature, and texture to define preferred drop localizations, as seen in cacti spines~\cite{malikHierarchicalStructuresCactus2016,juMultistructuralMultifunctionalIntegrated2012}, pitcher-plant trichomes~\cite{ChenUltrafast2018}, and spider silk~\cite{zhengDirectionalWaterCollection2010,helmerDewCatchers2010}. The relationship between substrate geometry, drop morphology, and energetics is an area of ongoing and fruitful investigation.

In the realm of microbiology, biomolecular condensates formed by liquid-liquid phase separation spatially localize due to wettability constraints \cite{gouveia2022capillary}, and they can apply capillary forces \cite{strom2024condensate} to reorganize intracellular materials. Fig. \ref{fig:examples}(d) shows one example of condensates wetting a fiber--namely, TPX2 on a curved microtubule. The occurrence of biomolecular condensates involves the wetting of various biological fibers and filaments \cite{wiegand2020drops}, including membrane tubules \cite{yu2025membrane}, cytoskeletal filaments such as microtubules \cite{volkov2024phase, gouveia2022capillary} and actin~\cite{feigeles2025protein}, and chromatin \cite{strom2017phase}. For example, branching microtubule nucleation that occurs during spindle formation is associated with biomolecular condensates of the protein TPX2, which coat microtubules then develop spatial patterns via the Rayleigh-Plateau instability \cite{setru2021hydrodynamic, travis2022microtubules}. Further, axial variations in the molecular structure of microtubules, which lead to differing affinities for various suspended proteins, are thought to be responsible for the accumulation of biomolecular condensates at microtubule ends \cite{akhmanovaTrackingEndsDynamic2008, gouveia2023TIPS}. Fig. \ref{fig:examples}(d) shows one example of condensates wetting a fiber--namely, TPX2 on a curved microtubule. These initial studies focused on condensates on straight fibers, and it has yet to be investigated how condensed phases are localized to curved regions of fibers or within arrays of curved fibers, including understanding the interplay of fiber elasticity and capillarity in the entrainment of the condensed phase \cite{zhao2025condensate}.

In this paper, we examine exactly this question. Specifically, we study the effects of axial fiber curvature on the equilibrium shape and surface free energy of a liquid drop on a cylindrical fiber. This deformation is often seen in nature, Fig. \ref{fig:examples}(e), and it is demonstrated for varying axial fiber curvatures in Fig. \ref{fig:examples}(f). The perturbation to the fiber geometry breaks axial symmetry and creates a curvature gradient along the radial direction relative to the center of curvature of the fiber centerline. Similar symmetry breaking occurs when gravity is introduced to the system of a drop on a cylindrical fiber; the addition of gravitational forces modifies both the equilibrium drop shapes and the stability limits of the barrel and clamshell configurations \cite{chouEquilibriumPhaseDiagram2011,guptaEffectGravityShape2021,de_ruiter_buoyant_2012}. Analogous questions arise regarding the morphology and energetics of drops on curved fibers. Specifically, we seek to learn (1) how fiber curvature affects the equilibrium shape of drops, (2) how the surface free energy of a drop at equilibrium changes with fiber curvature, and (3) how stability conditions for the barrel and clam-shell configurations are affected by fiber curvature.

We address these questions by studying drops in the barrel configuration on weakly curved fibers. First, we use a domain perturbation analysis to predict drop shape and energy up to second order in the dimensionless fiber curvature. We validate theoretical predictions of drop shapes for a variety of drop sizes, contact angles, and fiber curvatures with finite-element analysis implemented using the Surface Evolver program and with experiments conducted using drops of oil on curved metal wire. Further, we apply the perturbation analysis to discuss the energetics of the barrel shape on a curved fiber. 

The remainder of this paper is structured as follows. In Section \ref{sec:perturbation}, the domain perturbation approach is developed and its predictions are summarized. In Section \ref{sec:SE}, the application of Surface Evolver to investigate equilibrium drop shapes on curved fibers is described. The methods used for the experimental set up, imaging, and data analysis are
summarized in Section \ref{sec:experiments}. Results of theoretical, computational, and experimental investigations are synthesized and discussed in Section \ref{sec:results}. Finally, Section \ref{sec:conclusion} concludes the paper.

\section{Domain Perturbation Analysis}\label{sec:perturbation}
\subsection{Problem statement}
\begin{figure}[htbp!]
    \centering
\includegraphics[width=0.7\linewidth]{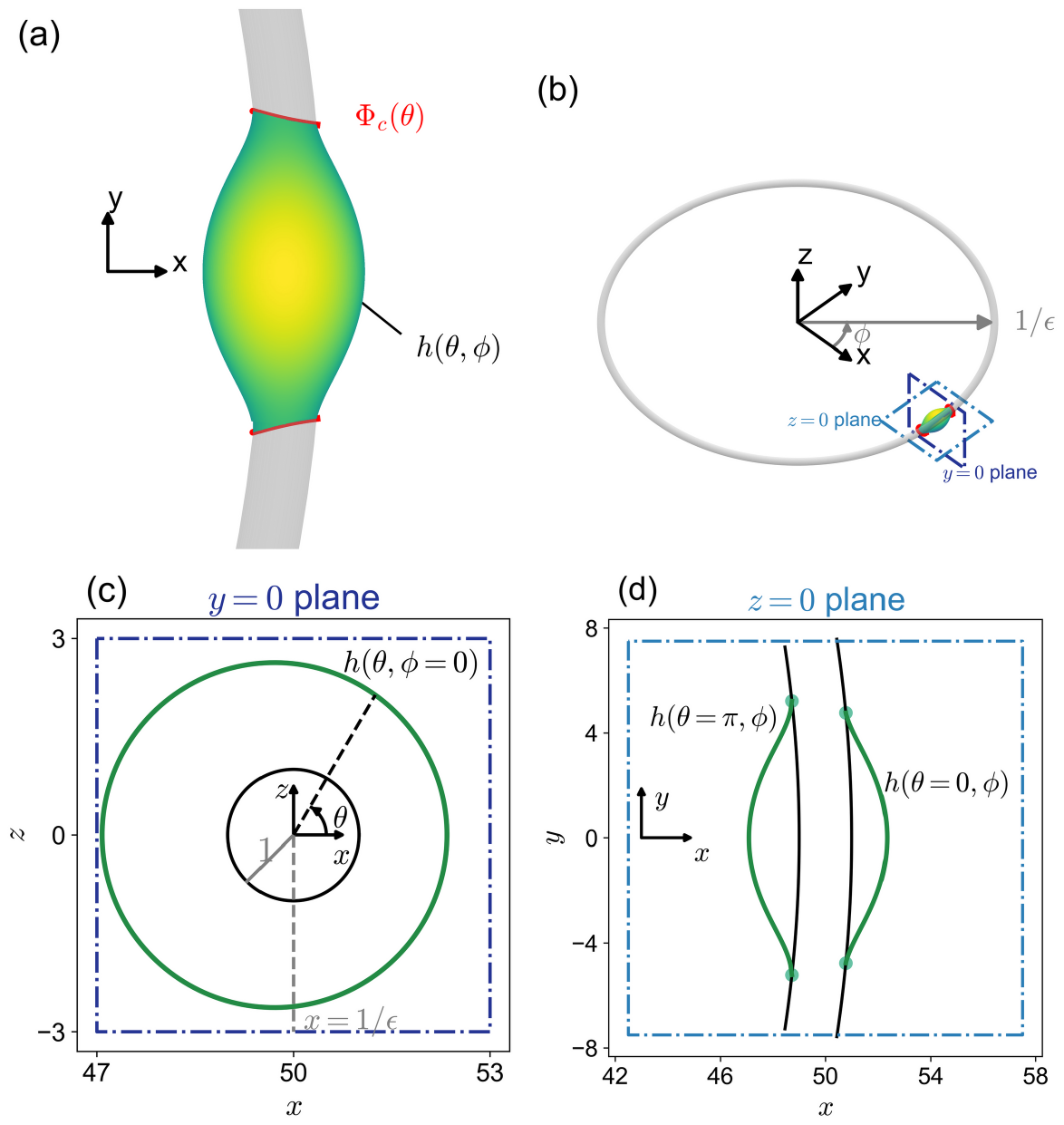}
    \caption{Coordinate system describing a drop on a curved fiber. (a) View from above of a drop on a curved fiber, looking down at the $xy$-plane. The drop surface is described by a function $h(\theta, \phi)$ in poloidal coordinates, with $\phi$ as the azimuthal angle and $\theta$ as the poloidal angle. Note that $\theta=0^\circ$ corresponds to the direction pointing away from the origin, which is located at the center of the torus. (b) View of a single drop sitting on a curved fiber represented as a torus. The radius of curvature, $1/\epsilon$, is much larger than the (dimensionless) drop dimensions. (c) A slice of the drop center in the $xz$-plane at $y=0$. The drop is deformed towards the center of the radius of curvature. (d) A slice of the drop mid-plane in the $xy$-plane at $z=0$. The drop extends further along the fiber contour on the inner part of the fiber. Note that in (a,c-d) the coordinate axes only indicate the directions and do not coincide with the origin, whose location is depicted in (b).}
    \label{fig:geometry}
\end{figure}

We consider a drop on a curved fiber with a uniform cylindrical cross-section of radius $a$.  The geometry of the problem is sketched in Fig. \ref{fig:geometry}(a-b), with all lengths
scaled by the fiber radius $a$. The centerline radius $a_c$ is assumed much larger than $a$, i.e., $\epsilon=a/a_c \ll 1$. It is convenient to use a form of toroidal coordinates based on the centerline radius, the angular position $\theta$ about the cross section (poloidal angle), and the angular position $\phi$ along the fiber centerline (azimuthal angle), called poloidal coordinates. We choose the origin for the cartesian coordinates $(x,y,z)$ as the center of the circle formed by the centerline and positioned so that the center of the drop is at $\phi=0$, corresponding to $y=0$. It is convenient to scale all lengths by $a$, since we will focus on drops comparable in size to the radius of the fiber. Thus, if the drop shape is denoted $h(\theta, \phi)$, with $h\rightarrow 1$ as the fiber is approached, then any point on the interface has position $\textbf{X}_s$, which depends on $\theta$ and $\phi$:
\begin{equation}
    \begin{split}
    &\textbf{X}_s(\theta, \phi)=\left \{x,y,z\right \} =\\ &\Big \{\left (\epsilon^{-1} + h(\theta, \phi)\cos \theta\right )\cos\phi, \left (\epsilon^{-1} + h(\theta, \phi)\cos \theta\right )\sin\phi ,h(\theta, \phi)\sin \theta \Big \}.
\end{split}\label{shape1}
\end{equation} 

We wish to find the shape function $h(\theta, \phi)$ for a drop of volume $v$, which we express in units of the fiber radius cubed as $V=v/a^3$, which has a contact angle $\alpha$ with the fiber. Cross-sections along the drop centerline are useful perspectives for understanding the drop deformations. Representative slices of the drop positioned on the curved fiber at the $y=0$ and $z=0$ planes are shown in Fig. \ref{fig:geometry}(c-d). The drop center of mass is shifted towards the center of curvature for the centerline, and the contact line correspondingly advances along the same side of the fiber.

If the surface tension is denoted $\gamma$, the gradient along the surface  ${\pmb\nabla}_s$,  and the unit outward normal $\textbf{n}$, then, neglecting gravitational effects, the equilibrium drop shape in dimensionless variables is obtained by solving
\begin{equation}
    2H={\pmb\nabla}_s \cdot \textbf{n} =\hbox{constant}=\frac{a\Delta p}{\gamma}=K,
    \label{YoungLaplace1}
\end{equation}where $\Delta p$ is the pressure difference between the drop and the ambient and $K$ is a constant; ${\pmb\nabla}_s \cdot \textbf{n}$ represents twice the mean curvature of any point on the liquid-air interface, i.e., ${\pmb\nabla}_s \cdot \textbf{n}=R_1^{-1}+R_2^{-1}$, where $R_1$ and $R_2$ are the two principal radii of curvature of a point on the liquid-air interface. The mean curvature can be represented using differential geometry for the arbitrary parametric surface $h(\theta,\phi)$, as shown in Appendix A. 

\subsection{Perturbation analysis}

For a drop of contact angle $\alpha$ and dimensionless volume $V$, the full expression for equation (\ref{YoungLaplace1}) is a nonlinear partial differential equation for the function $h(\theta, \phi)$ with a free contact line condition subject to both a contact angle constraint and volume constraint. This differential equation may be difficult to solve, and so specialized numerical solvers, such as Surface Evolver \cite{brakkeSurfaceEvolver1992,brakkeSurfaceEvolverStability1996}, have been developed to minimize surface energy to obtain the drop shape. Nevertheless, it is difficult to evaluate the role of the fiber curvature on the drop shape and energetics without solving the numerical problem for a large variety of conditions. For this reason, we sought to solve the problem using a perturbation ansatz in order to obtain the more tractable leading-order contributions of fiber curvature to the drop shape, surface energy, and drop shape stability.

Here, we employ a perturbation analysis of the drop shape similar to the approach of Ref. \cite{guptaEffectGravityShape2021}, where the influence of gravity on the shape of drops on fibers was analyzed. We assume that the small parameter $\epsilon$ is the fiber curvature multiplied by the fiber radius, $\epsilon = a/a_c \ll 1$. Furthermore,  for drop volumes comparable to $a^3$, the drop should be expected to span an angle $\phi = O\left (\epsilon =a/a_c\right ) \ll 1$. Hence, it is reasonable to develop an approximate solution assuming $\epsilon \ll 1$ and $\phi \ll 1$, which can be consistently implemented by defining $\phi = \eta \epsilon$ for $\epsilon\ll 1$ and $\eta =O(1)$.
It is then natural to seek a solution for the interface shape $h(\theta, \phi)$ according to 
\begin{equation}
    h(\theta, \phi; \epsilon) = h_0 (\eta) + \epsilon h_1 (\theta, \eta) +\epsilon^2 h_2 (\theta, \eta)+O\left (\epsilon^3\right),
    \label{perturbation_series}
\end{equation}where we assume that the leading-order term,
$h_0 (\eta)$, is axisymmetric, similar to a drop on a straight fiber, as previously calculated in detail \cite{carrollAccurateMeasurementContact1976}. The functions $h_1(\theta, \eta)$ and $h_2(\theta, \eta)$, which are the key outputs of this study, are, respectively, the first- and second-order corrections to the drop shape due to curvature. 
The first-order correction is important to understand the dominant perturbations to the drop shape, while both the first- and second-order corrections are necessary to understand the drop surface energetics.

The perturbation expansion (\ref{perturbation_series}) may be  substituted into the mean curvature expression in (\ref{YoungLaplace1}) to arrive at
\begin{equation}
    H(\theta,\eta; \epsilon)=H_0(\eta)+\epsilon H_1(\theta, \eta)+\epsilon^2 H_2(\theta, \eta)+O\left (\epsilon^3\right)
\end{equation}
such that the perturbation problem at each successive order is
\begin{equation}
    \begin{split}
        &2H_0(\eta)=K\\
        &H_{i>0}(\theta,\eta)=0.
    \end{split}
    \label{young_laplace_perturb}
\end{equation} 

There is a subtle feature of the perturbation analysis here. Namely, due to the mathematical structure of pressure being explicitly defined and volume being only implicitly defined by the pressure, we formally perform the perturbation at fixed pressure, where $K$ is a fixed $O(1)$ constant. Therefore, $K$ is defined independently of the perturbation parameter $\epsilon$. However, when considering varying $\epsilon$, the volume will change with correction of $O(\epsilon^2)$ at fixed $K$ value. Since we seek to impose a fixed volume, we alter the value of $K$ as a function of $\epsilon$, $K=K^\ast(\epsilon)$, in order to enforce a constant volume with varying $\epsilon$. In other words, the value of $K$ is iterated  until we have a fixed volume, $V$, corresponding to the value of $K^\ast(\epsilon)$. 


The differential equations in (\ref{young_laplace_perturb}) at each successive order are considerably simpler to solve than the original problem in (\ref{YoungLaplace1}), though care must be taken to transform both the mean-curvature expression and the boundary conditions (contact line position, contact angle, and volume constraint). The mathematical details involve several tedious algebraic steps that we include as appendices. In Appendix B, we set up the perturbation problem and describe the boundary conditions and constraints at each successive order of the perturbation expansion. In Appendix C, we review the solution to the leading-order problem of the barrel shape on a straight fiber, which is well known~\cite{carrollAccurateMeasurementContact1976}. Then, in Appendix D, we provide a solution to the first-order correction of the drop shape. In both Appendices C and D, we show how these shapes can be solved analytically with integral expressions. Alternatively, these shapes may be obtained by solving ordinary differential equations numerically, as similarly demonstrated for the drop deformation problem in \cite{guptaEffectGravityShape2021}. In Appendix E, we show the mathematical steps for the second-order solution, which requires numerically solving two ordinary differential equations. While the second-order  solution involves expressions of symbolic complexity, once obtained, they are evaluated simply with the same level of difficulty as for the first-order expression. For clarity, we next provide a strategy to the solution procedure that overviews the main outcomes presented in the appendices. 

\subsection{Strategy to the solution procedure}

Here, we briefly highlight the main steps of the perturbation analysis. At zeroth order, the barrel shape is recovered directly for the shape function, $h_0(\eta)$, as defined by the problem for $H_0(\eta)$. This solution may be represented as an integral as shown in equation (\ref{zeroth_order_solution}), which can be expressed in terms of elliptic integral functions \cite{carrollAccurateMeasurementContact1976}. For the barrel solution, the drop shape extends a distance $\eta=L_0$ from its center at $\eta=0$,  as established using the given drop volume, $V$.  

The first-order correction can be expressed in a separable form
\begin{equation}
    h_1(\theta,\eta)=q_1(\eta)\cos\theta.
\end{equation}Clearly, the perturbation assumption is useful in simplifying the $\theta$-dependence at this order, as it indicates a breaking of symmetry about the centerline of the fiber. We note that $q_1(\eta)<0$ corresponds to a deflection of the drop towards the center of curvature of the centerline of the fiber
and an advancement of the contact line also toward the center of curvature, 
which is typically the scenario over the parameter space tested. The integral expression for $q_1(\eta)$ is given in equation (\ref{q1_solution}), although one may also simply integrate the ordinary differential equation for the corresponding  boundary-value problem. 

The second-order correction takes the form
\begin{equation}
    h_2(\theta,\eta)=q_{20}(\eta)+q_{22}(\eta)\cos \left (2\theta \right ).
\end{equation}
The signs of $q_{20}(\eta)$ and $q_{22}(\eta)$ correspond to particular deformation modes of the drop. Positive $q_{20}(\eta)$ implies a uniform deformation of the drop about the fiber axis.  Positive $q_{22}(\eta)$ corresponds to deformation of the drop with thinner regions at the top and bottom of the fiber and thicker regions on the inner and outer curves of the fiber. Again, the perturbation analysis  simplifies the $\theta$-dependence at this order. 


In addition to the perturbation approach in equation (\ref{perturbation_series}), the location of the contact line is not known, so we use a domain perturbation approach to describe its position. Using the symmetries of the contact line at each order, we have the contact line position defined by the function $\Phi_c(\theta)$,
\begin{equation}
        \Phi_c(\theta)=\epsilon \left (L_0+\epsilon L_1 \cos \theta+\epsilon^2(L_{20}+L_{22}\cos(2\theta))\right ).
\end{equation}
The constant $L_0$ is determined by the zeroth-order solution, and the constants $L_1$, $L_{20}$, and $L_{22}$ are determined at higher orders. For small $\epsilon$, the dominant correction will appear as a $\cos\theta$ deformation of the contact line.

For each order, with this simplified $\theta$-dependence, the problem may be posed as a set of ordinary differential equations,
\begin{equation}
    q_{j}''+B(\eta)q_j'+B_j(\eta)q_j+C_{j}(\eta)=0,
\end{equation}
solved over the domain of the leading-order solution, $0\leq\eta\leq L_0$. The non-constant coefficients $B(\eta)$, $B_j(\eta)$, and $C(\eta)$ are  known explicitly in terms of the previous order solutions. The domain perturbation approach gives boundary conditions for each of these differential equations evaluated at the base extent, $\eta=L_0$. The combination of symmetry, contact line condition, and contact angle give sufficient information to fully specify the boundary conditions as well as the contact line constants $L_0$, $L_1$, $L_{20}$, and $L_{22}$.
 
To summarize, the perturbation analysis converts a nonlinear partial differential equation with free boundaries into successive sets of ordinary differential equations and boundary conditions describing a small set of modes in the poloidal angle $\theta$. These problems at first and second order are straightforward to solve. One challenging aspect, however, is that the perturbation analysis employed here substitutes the numerical difficulties of solving the full problem in (\ref{YoungLaplace1}) with some symbolic complexity in (\ref{young_laplace_perturb}), especially when pursuing the second-order correction. To prevent any errors, the calculation of the resulting expressions was completed with Mathematica and symbolic Python scripts. The Python script that symbolically calculates each intermediate term in the perturbation problem is provided in the Supplementary Material. Once the expressions are tabulated, it is straightforward to implement each condition. We solved the perturbation problem at each order using a Python script using functions from scipy.integrate for boundary-value problems, with all inputs specified in Appendices A-D.

Finally, the drop volume, surface area,  and surface energy may be calculated from the shape functions. The leading-order corrections to the drop volume and area enter at $O\left(\epsilon^2\right)$ due to symmetry, which is the very reason that we sought the second-order correction. For the dimensionless energy $U$ (the energy 
expressed in units of $\gamma a^2$) at a specified pressure $K$, we write
\begin{equation}
    U=U_0+\epsilon^2 U_2+O\left (\epsilon^3\right) , 
\end{equation}
and the volume $V$ also has a second-order correction
\begin{equation}
    V=V_0+\epsilon^2 V_2 +O\left (\epsilon^3\right).
\end{equation}
The expressions for the surface areas and surface energies are provided in Appendix F. The correction to the drop volume is described by equation (\ref{V_correction}). For each value of dimensionless volume $V$, $\epsilon$, and $\alpha$, the problem is solved using the perturbation technique up to second order, and the drop's shape, volume, pressure, and surface energy are evaluated consistently up to second order. Again, to reach a desired volume, $V$, the pressure value, $K$, is adjusted using an iterative approach based on the secant method until the fixed volume is satisfied within a tolerance, i.e., 
$K=K^\ast(\epsilon)$.  We denote the pressure and energy at fixed volume as $K^\ast(\epsilon)$ and $U^\ast(\epsilon)$, respectively.

\section{Numerical Simulations}
\label{sec:SE}
The equilibrium drop shapes were investigated numerically with finite-element simulations performed using the public domain software Surface Evolver \cite{brakkeSurfaceEvolver1992,brakkeSurfaceEvolverStability1996}, which is a program that minimizes, via gradient descent, the energy (associated with, e.g., surface tension or gravity) of a discretized surface subject to constraints. One of its numerous applications is the examination of the equilibrium shapes of liquid drops on a single fiber \cite{chouEquilibriumPhaseDiagram2011,mchaleGlobalGeometryEquilibrium2002,mchaleShapeStabilitySmall2001} and pairs of fibers \cite{bedarkerCapillaryTorque2009,bedarkarWettingLiquidDroplets2010,virozubThreeDimensional2009,wuDropletsWettingFilament2010}.

In Surface Evolver, the free surface of the drop is modeled as a tube that encircles a short section of a toroidal solid (the fiber). The two ends of the tube are constrained to lie on the surface of the fiber, so that the free surface and the wetted section of the fiber enclose an annular volume.  As in the theory, the system is non-dimensionalized using the fiber radius, $a$, as the characteristic length scale and the surface tension of the liquid-air interface, $\gamma$, multiplied by $a^2$, i.e., $\gamma a^2$, as the energy scale.  The initial length of the tube in the toroidal direction was set to half of the length of an equilibrium barrel drop with the same volume and contact angle on a straight cylindrical fiber \cite{carrollAccurateMeasurementContact1976}, and its cross-section was then scaled so that the tube enclosed the target volume. Initializing the drop to be shorter than its equilibrium length allowed the drop to grow outwards to its final length over the course of the energy minimization, which led to improved stability of the calculations. The vertices composing the contact line were pinned to a the surface of torus with minor radius of 1 and major radius of $1/\epsilon$, and they were constrained to evenly spaced toroidal rails to prevent edges from short-cutting across the curved surface. Equilibrium shapes were obtained by implementing a series of mesh refinements, gradient descent iterations, and mesh grooming operations. Appendix \ref{app:surface_evolver} contains additional details the the Surface Evolver simulations, including a validation against exact solutions for barrel drops on cylinders and discussions of convergence. The full set of Surface Evolver simulations, spanning values of $\epsilon$ from 0.01 to 0.1 for volume $V = 100$ and contact angles $\alpha= 0^\circ,10^\circ$ is included in the Supplementary Material. 


\section{Experiments}
\label{sec:experiments}
\subsection{Experimental Setup}
    The shapes of drops on curved fibers were measured experimentally by using confocal microscopy (described in Section \ref{sec:experiments}.B) to image drops of oil on metal wire. Small drops of silicone oil (Sigma Aldrich, product number 378356) and mineral oil (Sigma Aldrich, product number 330760) were used to achieve two different contact angles. 

The oils were dyed with Nile Red (Sigma Aldrich, product number 72485) at a concentration of 10 $\mu$g of dye per 1 mL of oil for visualization. To improve precision while working with small quantities of dye, 20 mL of a stock solution of 200 $\mu$g of dye per 1 mL of oil was created, then that solution was used to create 20 mL of the working solution. Nile Red dye does not dissolve easily in silicone oil, so to create the stock solution of silicone oil, the dye was dissolved in small volume of acetone before being combined with oil, and the acetone was later evaporated so that only dye and oil remained. The solution was then filtered using a syringe filter with a 10 $\mu$m pore size to remove any dye that had precipitated.

The fibers used in the experiments were comprised of spring-tempered 302/304 stainless steel wire (MWS Wire Industries) that had a radius of $a = 50~ \mu$m. Equilibrium contact angles were approximately $\alpha = 0^\circ$ for silicone oil and $\alpha = 20^\circ$ for mineral oil.  A planar loop of wire was formed by bending a length of wire then clamping its free ends between two metal washers. Different curvatures could be obtained by adjusting the length of wire used to form the loop. Small drops of oil were deposited onto the wire after it was cleaned with acetone.


The influence of gravity on the drop shape is captured by the Bond number, which is defined using the fiber radius~\cite{guptaEffectGravityShape2021}, $\mathrm{Bo} = \Delta\rho g a^2/\gamma$, where $\Delta \rho$ is the density difference between the liquid and the surrounding fluid. Here, the surrounding fluid is air, whose density is negligible compared to that of oil. The silicone oil and mineral oil had densities $\rho = 960$ kg/m$^3$ and $\rho = 860$  kg/m$^3$L, respectively. Drop volumes ranged from $v =6$ nL to $V_\mathrm{dim}=30$ nL, corresponding to dimensionless drop volumes ranging from roughly $V= 50$ to $V=300$. Since the surface tensions of silicone oils and mineral oils with air range between  approximately 
$\gamma = 15$ mN/m and $\gamma = 30$ mN/m (see, for example, \cite{ricci1986density,mulero2021recommended,degennesCapillarityWettingPhenomena2004}), Bond numbers in experiments were small, $\mathrm{Bo} \approx 10^{-3}$, so 
gravitational effects on drop shape were minimal, and drops were assumed to be symmetric about the $z=0$ plane when analyzing experimental data. Further, the drops were oriented with gravity pointing in the $-z$ direction such that any small effect of gravity would not affect the deformation of the drop in the plane of curvature of the wire.

\subsection{Imaging and Data Acquisition}

The loop assembly was placed on a 50 mm diameter \#1.5 coverslip glass-bottom petri dish (MatTek Corporation), then mounted onto the confocal microscope (Nikon Ti2 Eclipse microscope with AX/AX R confocal system) for viewing. A 10x objective (Nikon CFI Plan Apochromat Lambda D 10X) with a working distance of 4 mm and NA=0.45 and a 488 nm laser were used to image the fibers with drops. The bottom and top of the drops of varying sizes and shapes were located, and a $z$-stack acquisition via the Nikon NIS Elements software was conducted over the drops for data analysis. The TI2 ZDrive was used for the $z$-stack acquisition. While the fiber obstructed the signal acquisition above the fiber $z = 0$ plane, we used the full image stack to locate the $z = 0$ plane. Images used in the data analysis for both the silicone oil and mineral oil cases had a pixel size of 1.726 $\mu$m and a $z$-step size of 250 nm. The data analysis procedure is provided in detail in Appendix H.

\section{Results and Discussion}
\label{sec:results}

\begin{figure*}[htbp!]
    \centering
    \includegraphics[width=1\linewidth]{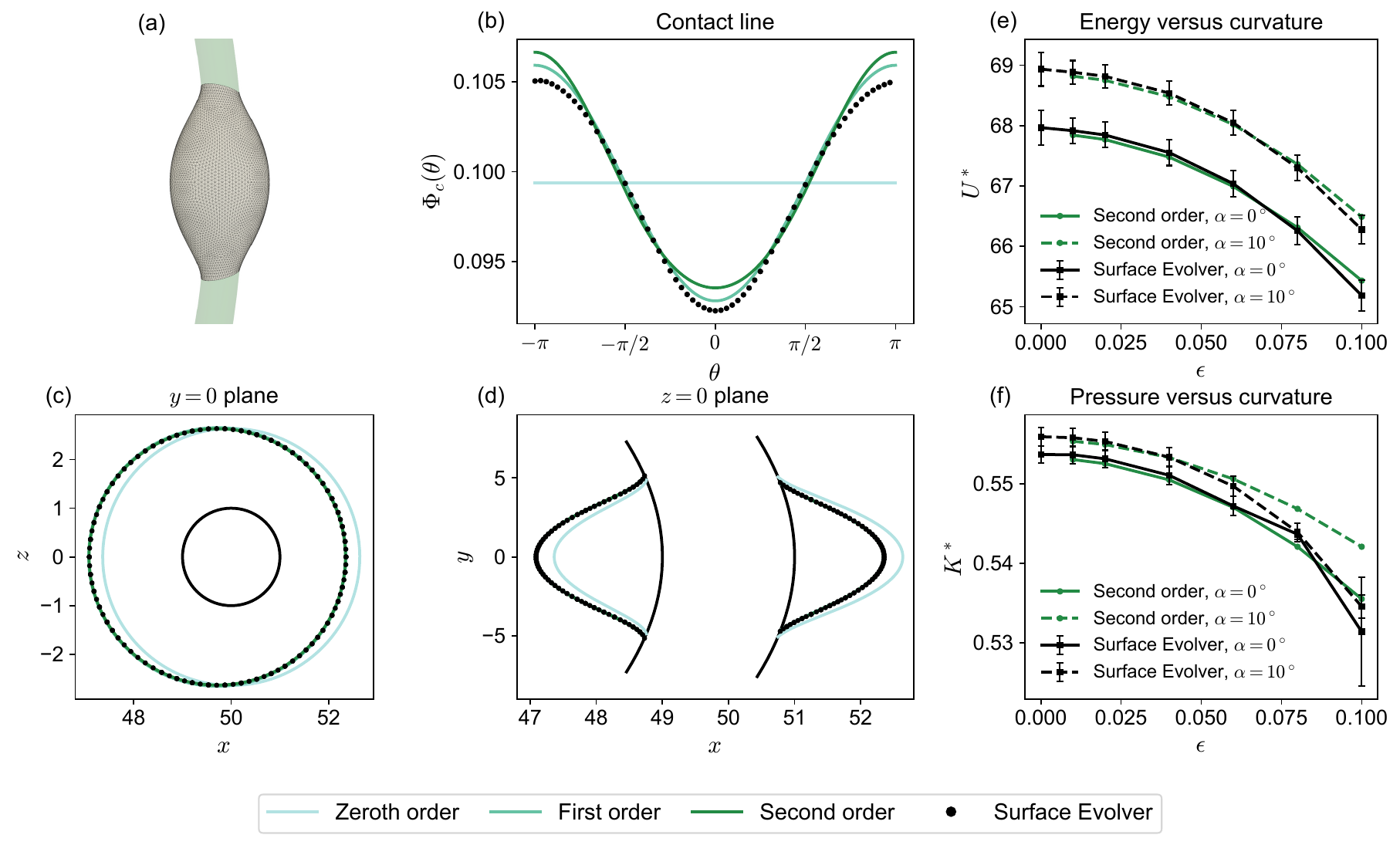}
    \caption{Direct numerical calculation of drop shape using Surface Evolver. In each plot, the Surface Evolver shape is compared to the perturbation solution at different orders of $\epsilon$. In all cases, for this level of curvature, the first-order solution is able to capture the drop shape. (a) Sample mesh for the Surface Evolver simulation for $V=100$, $\alpha=10^\circ$, and $\epsilon=0.02$.  (b) Contact line position for the Surface Evolver simulation. (c) $y=0$ plane slice of the drop shape. (d) $z=0$ plane slice of the drop shape. (e) Surface energy, $U^\ast$, in units of $\gamma a^2$ and (f)  pressure, $K^\ast$, in units of $\gamma/a$, as functions of fiber curvature, $\epsilon$, with fixed drop volume $V=100$.}
    \label{fig:surf_evolv}
\end{figure*}

\subsection{Comparing numerical simulations and perturbation theory}
First, the drop shapes predicted by the perturbation analysis were validated using Surface Evolver. Fig. \ref{fig:surf_evolv}(a-d) shows a drop with $V=100$, $\epsilon=0.02$, and $\alpha=10^\circ$. The drop shape closely matches between the full numerical simulation and the perturbation solution. The contact line shape $\Phi_c(\theta)$ produced by the perturbation solution displayed in Fig. \ref{fig:surf_evolv}(b), which is primarily composed of a mode proportional to $\cos\theta$, matches the angular deflection computed by Surface Evolver. We note, however, a constant shift between the two, amounting to a relative difference of approximately 1\% at $\alpha = 10^\circ$; similar shifts are observed for simulations of barrel drops on straight fibers, and they arise at low contact angles because the drop length converges more slowly under mesh refinement (Appendix~\ref{app:surface_evolver}). The drop deflection towards the direction of curvature is also quantitatively reproduced, as shown in the sections in Fig. \ref{fig:surf_evolv}(c-d). 

We next plot the dimensionless surface energy, $U^\ast$, and the pressure, $K^\ast$, at a fixed volume of $V=100$, as a function of the curvature, $\epsilon$, as shown in Fig. \ref{fig:surf_evolv}(e-f). For these large wetting drops, the direct numerical solution and the second-order perturbation solution shows that an increase in the curvature leads to a decrease in the surface energy and pressure, roughly in a quadratic relationship. Thus, the curve of the fiber centerline leads to a drop shape that reduces the overall surface energy for a barrel drop at equilibrium for this choice of parameters. There is strong agreement in the surface energy and pressure from the numerical and perturbation solutions for small $\epsilon$. These simulated values lie slightly above the perturbation solution; this is expected, because in simulations the energy is minimized for a surface composed of small triangles, and not a smooth surface. Extrapolation based on the convergence of the energy and pressure with mesh size yields values closer to those for a smooth surface (see Appendix~\ref{app:surface_evolver}). As $\epsilon$ increases, the agreement deteriorates, as expected from the truncation of the perturbation expansion. For $\alpha = 0^\circ$ at the largest curvatures modeled here, the simulated pressure appears to be sensitive to how the mesh resolves the contact line, which likely accounts for the larger uncertainty in the simulation values at $\epsilon = 0.10$. See Appendix~\ref{app:surface_evolver} for further details regarding the Surface Evolver simulations.

Surface Evolver simulations were conducted for a limited set of parameters, described earlier and shown in Fig.~\ref{fig:surf_evolv}, due to the well-documented instability for drops on straight cylindrical fibers that arises at low volumes and high contact angles; this instability leads to a transition from a barrel configuration (drop fully encloses the fiber) to a clamshell configuration (drop sits on one side of the fiber)~\cite{mchaleShapeStabilitySmall2001,eralDropsFunctionalFibers2011}. In cases where the barrel configuration is unstable, Surface Evolver can identify the transition to a clamshell configuration. Appendix~\ref{app:surface_evolver} elaborates on the convergence and stability of the simulations. As we approach the stability boundary, the simulations begin to converge irregularly (e.g., the case $\alpha = 0^\circ$, $\epsilon = 0.10$, $V=100$). 


\begin{figure*}[htbp!]
    \centering
    \includegraphics[width=\linewidth]{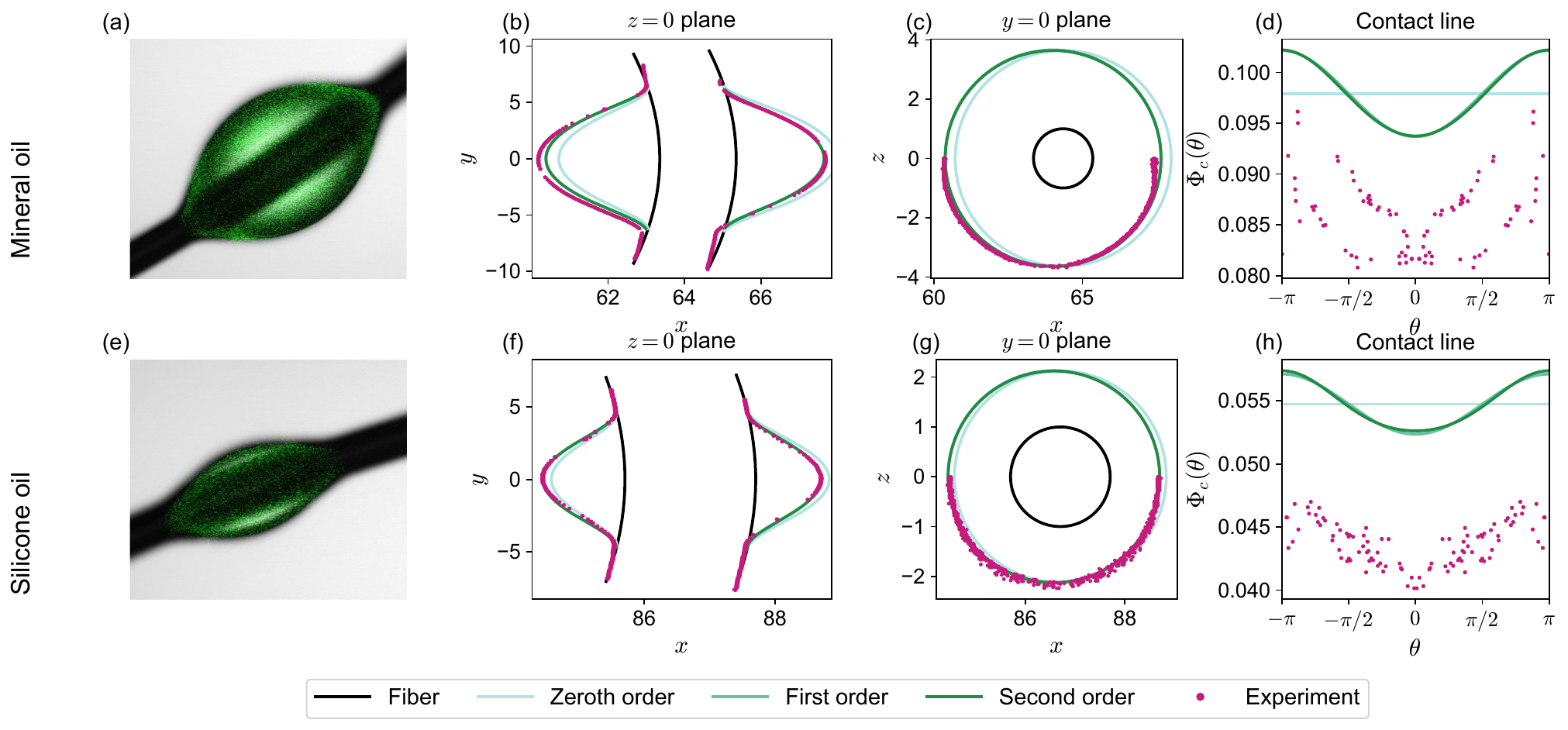}
    \caption{Experimental drop shapes measured by confocal microscopy. (b-d) The results displayed characterize the mineral oil drop in (a). (f-h) The results displayed characterize the silicone oil drop in (e). In each plot, the extracted experimental drop shape is compared to the perturbation solution at varying orders of $\epsilon$. In all of these snapshots, the first-order solution captures the drop shape. (a,e) drops of mineral oil (a) and silicone oil (e) on a curved stainless steel wire of diameter of 100 $\mu m$. The extracted volumes and curvatures are $V=260$ and $\epsilon=0.016$ for the mineral oil drop and $V=53$ and $\epsilon=0.012$ for the silicone oil drop. (b-e, f-h) Each row of images compares the extracted profile for the $z=0$ plane (b,f), the $y=0$ plane (c,g), and the contact line (d,h). Since the drop is being imaged from below, only half of the drop is clearly visible by confocal microscopy, and so only the half of the drop $z<0$ is experimentally accessible. Note that the exact contact line is difficult to extract from the image due to the small contact angles and the diffuse signal at the three-phase junction. This leads to an erroneous signal 
    within the fiber (b,d) and shifted contact points (d,h). The voxels that are extracted on the contact line are combined from each side of the contact line (+ and - $y$) to create a single contact line plot.   }
    \label{fig:exp_compare}
\end{figure*}






\subsection{Comparing experimental measurements and perturbation theory}
We next sought to confirm the theoretical predictions experimentally using wetting drops on weakly curved fibers. The drop volume and shape are extracted by imaging fluorescent oil drops on a stainless steel wire with confocal microscopy from below, as shown in Fig. \ref{fig:exp_compare}. Data were acquired for mineral oil drops (shown in Fig. \ref{fig:exp_compare}(a--d)) and silicone oil drops (shown in Fig. \ref{fig:exp_compare}(e--g)). While the curvature and drop profile can be clearly extracted using our processing procedure (Fig.~\ref{fig:drop_profile_extraction}), there are a few discrepancies at the contact line of the drop due to the resolution limit of the fiber boundary. Furthermore, due to obstruction by the wire, only the bottom half of the drops could be reliably extracted from the imaging. 

The drop shapes measured experimentally are directly plotted alongside the perturbation predictions for the center slices of the drop and the contact lines in Fig. \ref{fig:exp_compare}(b-d, f-h). For the mineral oil, the contact angle is assumed as $\alpha=10^\circ$, while for the silicone oil, the contact angle is assumed as $\alpha=0^\circ$. Overall, the drop shape was closely reproduced by the perturbation expansion, including (i) the deflection of the drop towards the inside of the curvature and (ii) the advancement of the contact line on the inner part of the curvature dominated by a $\cos\theta$-dependence. The first-order correction is sufficient to capture the drop deformations with these weakly curved fibers, where the second-order correction provides negligible refinement. 


\subsection{Surface energy and stability}

\begin{figure}[htbp!]
    \centering
    \includegraphics[width=1.0 \columnwidth]{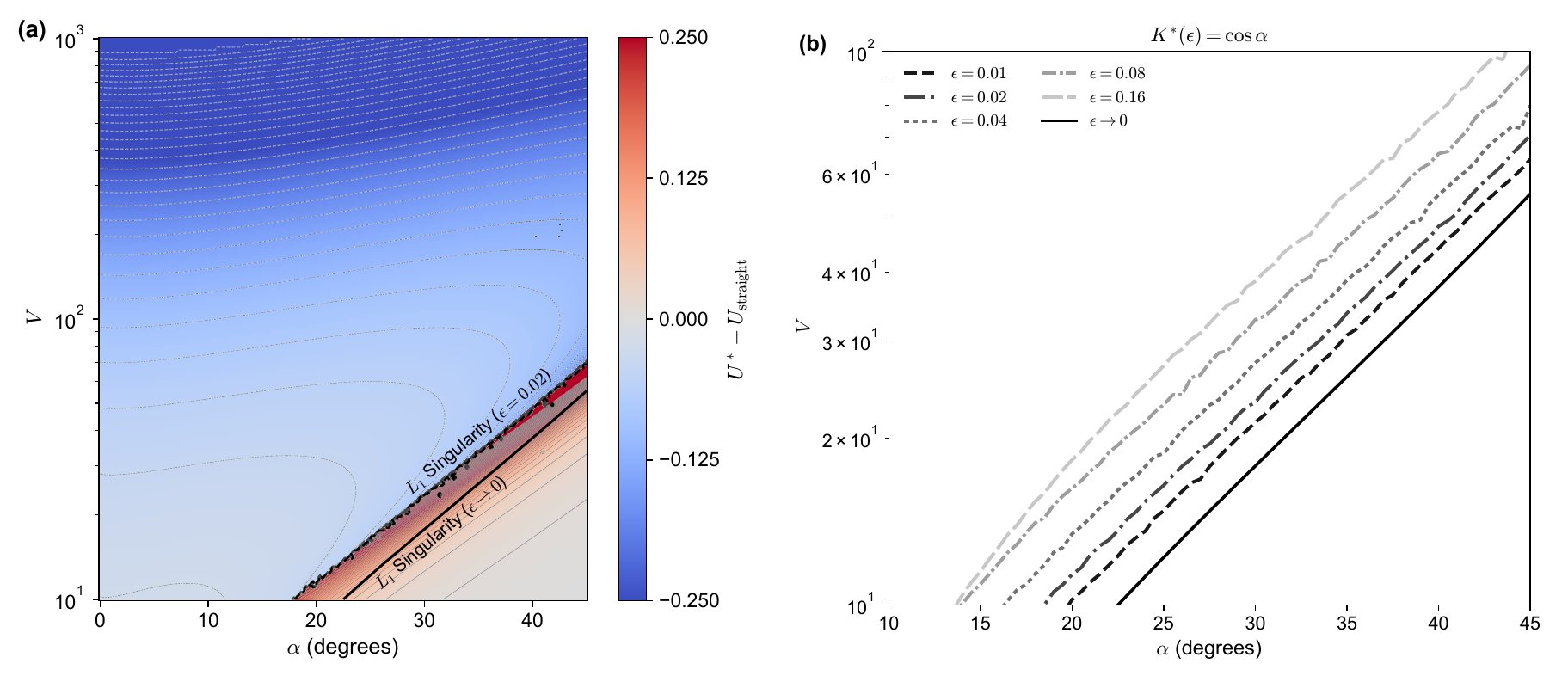}
    \caption{Surface energy analysis. (a) Change in energy of a curved fiber compared with that of a straight fiber computed using the perturbation analysis up to second order, $U^\ast(\epsilon)-U_\mathrm{straight}$, for a fixed fiber curvature $\epsilon=0.02$, plotted as a function of drop volume $V$ and contact angle $\alpha$. Note that $U_\mathrm{straight}=U^\ast(\epsilon=0)$. The energy is plotted in units of $\gamma a^2$ and the color bars are saturated at $\pm0.25$.  Blue (red) regions indicate parameters for which an equilibrium barrel drop on a curved fiber has lower (higher) energy than on a straight fiber. The solid line corresponds to singularities in the perturbation solution at first-order in $L_1$ for a straight fiber as $\epsilon\rightarrow 0$. The singularity in $L_1$ at the plotted value of $\epsilon=0.02$ occurs where the sign of the energy changes from negative to positive in the plot. (b) Threshold of the first-order singularity in $L_1$ for different fiber curvatures, $\epsilon$. As $\epsilon$ increases at fixed volume, the unstable values of contact angle $\alpha$ decreases.}
    
    \label{fig:energetics}
\end{figure}

While the base configuration of an axisymmetric barrel on a straight fiber is known to be unstable for small drop sizes \cite{mchaleShapeStabilitySmall2001}, the role of fiber curvature on drop stability remains less well understood. This section concerns the implications of the perturbation solution for the effects of fiber curvature on the surface energy and stability of the equilibrium barrel configuration of a drop on a curved fiber. To facilitate this discussion, the change in energy between a barrel drop on a curved fiber with $\epsilon = 0.02$ and a barrel drop of the same volume on a straight cylindrical fiber, $U^\ast(\epsilon=0.02)-U_\text{straight}$, computed up to second order is shown as a function of drop volume and contact angle in Fig. \ref{fig:energetics}(a).

At first order in the perturbation expansion, a divergence of the magnitude of the function $q_1(\eta)$ and consequently $L_1$ (see \eqref{eq:q1BC2} in Appendix B) occurs when the pressure difference across the interface and the contact angle satisfy $K^\ast(\epsilon)=\cos\alpha$. This singularity is associated with an instability causing a topological transition between a barrel configuration, in which liquid completely encircles the fiber, and a clamshell, in which liquid rests on one side of the fiber; barrels are stable above the line $L_1$, and clamshells are stable below. This is a general result of the drop shape at first order, recognized for generic shape perturbations \cite{carrollEquilibriumConformationsLiquid1986,mchaleShapeStabilitySmall2001}.

The location of the singularity in $L_1$ for $\epsilon\rightarrow0$ is shown by the solid line in Fig. \ref{fig:energetics}(a). The line where the energy contours are densely packed and the energy difference changes sign from negative to positive is where the singularity occurs for the plotted value of $\epsilon=0.02$. The locations of this instability for various $\epsilon$ are plotted in Fig. \ref{fig:energetics}(b). Notably, at fixed volume, the location of the contact angle  at which the instability occurs decreases with increasing fiber curvature (shifting left in the plot).  

Above the line on which the first-order singularity in $L_1$ occurs, in the region in which the barrel configuration is stable, the energy difference between a barrel drop on a curved fiber and on a straight fiber is negative. That is, an equilibrium barrel drop of constant volume is at a lower, more favorable energy state on a curved fiber than on a straight one. On the opposite side of the first-order instability line, in the region where the clamshell configuration is stable, the energy difference is higher. 

The reduced energy for a stable equilibrium barrel drop on a curved fiber compared to one on a straight fiber suggests a potential mechanism for passive transport of drops on fibers with axial gradients in curvature. This energetic feature is consistent with a decrease in pressure with increasing curvature, $\epsilon$, in Fig. \ref{fig:surf_evolv}(f). If a drop is placed on a fiber with a curvature gradient, there is a favorable pressure gradient that encourages transport to higher curvature regions, consistent with other passive transport mechanisms on non-uniform geometries \cite{lorenceauDropsConicalWire2004}.

Furthermore, the topography of the energy surface above the first-order singularity region is non-monotonic. For the largest droplets, the energy difference at fixed volume reduces in magnitude (becomes less negative) as the contact angle increases. For smaller droplets, this trend reverses, and the energy difference at fixed volume increases in magnitude (becomes more negative) as it approaches the first-order singularity region.

\section{Conclusion}
Broken symmetry due to the curvature of a fiber along its axis has significant effects for the drop morphology and energetics. Using a perturbation analysis and comparisons to full numerical simulations and experiments, we are able to characterize the drop deformation produced by fiber curvature. We find that, typically, drops are deflected towards the center of the radius of curvature, with the contact lines advancing along the inner surface. The shape perturbation is captured primarily by just one mode in the poloidal angle, $\theta$, with amplitude proportional to the fiber curvature, $\epsilon$. Terms up to second order in $\epsilon$ contribute to the surface energetics differences due to the curvature of the fiber, $U-U_0\propto \epsilon^2$. Generally, for stable barrel drops, the energy change due to fiber curvature is negative, i.e., favorable. A singularity in the perturbation solution at first order corresponds to the barrel-to-clamshell transition boundary, and the perturbation solution possesses singularities at second order whose potential physical consequences remain to be confirmed.

Our study of barrel drops on curved fibers is one example of how the shape, energetics, and dynamics of drops on fibers with broken symmetries may be understood by considering weak perturbations from known base states. Other fiber deformations, such as helical pitch, may be combined with the toroidal curvature to describe more general fiber geometries. We note that because the leading-order drop shape is that for a straight fiber, first-order corrections for the fiber curvature effect could be additively combined with those for other drop deformation mechanisms, e.g., gravity \cite{guptaEffectGravityShape2021}, with the same base state. 

We found that, for drops in the barrel regime, energy generally decreases with increasing fiber curvature, with the energy difference scaling with the square of the fiber curvature. Drop migration due to gradients in mean curvature has been observed on conical fibers, and our results indicate that similar transport mechanisms may arise from axial gradients in fiber curvature. Such effects of geometry may be significant, for example, in determining the localization and resulting function of biomolecular condensates on nanoscale filaments. Furthermore, engineered fibers with controlled axial curvature gradients could be utilized for the passive transport of liquid drops. The modeling approach we have demonstrated here, along with numerical and experimental validation, yields important physical understanding of equilibrium drop configurations on fibers that may aid not only the understanding molecular biology, but also for interpreting biological adaptations to water scarcity and engineering passive liquid transport systems, e.g. for fog harvesting.


\label{sec:conclusion}


\section*{Acknowledgments}
 J.P.d.S. was supported by the Omenn-Darling Bioengineering Institute Innovators (ODBI2) Postdoctoral Fellowship. K.W. was supported by the National Science Foundation Graduate Research Fellowship Program under Grant No. DGE-2444107. This research was partially supported by the U.S. National Science Foundation Materials Research Science and Engineering Center at Princeton DMR-2614599. This research was also funded by NSF Grant No. DMS/NIGMS 2245850.

 ChatGPT 5.6 and Astra 6.2, and Claude Fable 5.2 and Opus 5.5 were used in organizing and automating codes and checking mathematical results using symbolic computations. The mathematical workflow and steps were devised by the authors and have been independently verified.


\bibliography{ref}
\newpage

\appendix

\setcounter{figure}{0}
\renewcommand{\thefigure}{\thesection.\arabic{figure}}

\section{Differential geometric measures of the interface curvature}
We seek to model the mean curvature, $H$, in terms of the function $h(\theta,\phi)$. We do so by using definitions from differential geometry~\cite{abbena2017modern}, which are expounded below.

A first (non-normalized) tangent vector is defined by
\begin{equation}
    \textbf{r}_\theta(\theta,\phi) = \partial \textbf{X}_s/\partial \theta,
\end{equation}
and a second (non-normalized, non-orthogonal) tangent vector is defined by
\begin{equation}
    \textbf{r}_\phi(\theta,\phi) = \partial \textbf{X}_s/\partial \phi.
\end{equation}
The unit normal can be defined by
\begin{equation}
    \textbf{n}(\theta,\phi) = \frac{\textbf{r}_\theta(\theta,\phi)\wedge\textbf{r}_\phi(\theta,\phi)}{\left| \textbf{r}_\theta(\theta,\phi)\wedge\textbf{r}_\phi(\theta,\phi)\right|}.
\end{equation}The unit tangent vector to the interface, directed around the fiber cross-section, is 
\begin{equation}
    \textbf{t}_1(\theta,\phi) = \frac{\textbf{r}_\theta(\theta,\phi)}{\left | \textbf{r}_\theta(\theta,\phi)\right |}.
\end{equation} The second tangent vector to the interface is defined by\begin{equation}
    \textbf{t}_2 (\theta,\phi)= \textbf{n}(\theta,\phi)\wedge\textbf{t}_1(\theta,\phi).
    \end{equation}

From differential geometry, we can symbolically define the mean curvature in terms of the following differential measures of the parametric surface ~\cite{abbena2017modern}, related to the first and second fundamental forms of the parametric surface, $I$ and $II$,
\begin{subequations}
    \begin{equation}
E = \mathbf{r}_\theta \cdot \mathbf{r}_\theta, 
\qquad 
F = \mathbf{r}_\theta \cdot \mathbf{r}_\phi, 
\qquad 
G = \mathbf{r}_\phi \cdot \mathbf{r}_\phi.
\end{equation}
\begin{equation}
I = E\, d\theta^2 \;+\; 2F\, d\theta d\phi \;+\; G\, d\phi^2,
\end{equation}
\begin{equation}
e = \mathbf{r}_{\theta\theta} \cdot \hat{\mathbf{n}}, 
\qquad 
f = \mathbf{r}_{\theta\phi} \cdot \hat{\mathbf{n}}, 
\qquad 
g = \mathbf{r}_{\phi\phi} \cdot \hat{\mathbf{n}}.
\end{equation}
\begin{equation}
II = e\, d\theta^2 \;+\; 2f\, d\theta d\phi \;+\; g\, d\phi^2.
\end{equation}
\end{subequations}

The mean curvature is then defined by
\begin{equation}
H = \frac{eG - 2fF + gE}{2\,(EG - F^2)}.
\end{equation}

\section{Perturbation expansion}
First, we show the key equations that are solved for the mean curvature to arrive at the equilibrium drop shape using perturbation analysis. The mean curvature expansion is given by
\begin{equation}
    H(\theta,\eta)=H_0(\eta)+\epsilon H_1(\theta, \eta)+\epsilon^2 H_2(\theta, \eta)+\dots
\end{equation}
such that the equation that must be satisfied at each order is
\begin{equation}
    \begin{split}
        &2H_0(\eta)=K\\
        &H_{i>0}(\theta,\eta)=0.
    \end{split}
\end{equation}

The expansions can be carried out in successive orders of $\epsilon$, with $h_0^\prime$ corresponding the $dh_0/d\eta$,
\begin{subequations}
\begin{equation}
H_0(\eta) \;=\;
\frac{1 + (h_0')^2 - h_0 h_0''}
     {2 \, h_0 \, \bigl(1+(h_0')^2\bigr)^{3/2}},
\end{equation}

\begin{equation}
\begin{aligned}
H_1(\theta,\eta)
={}&
\frac{h_0^3}{2 \, \Bigl( h_0^2 \bigl(1+(h_0')^2\bigr) \Bigr)^{5/2}}
\\
&\times \Bigg\{
-\cos\theta \, h_0^3 \Bigl( -2 + (h_0')^2 \Bigr) h_0''
\\
&- h_0\, h_0'\, \Bigl(1+(h_0')^2\Bigr)\, h_{1\eta}
\\
&+ h_0^2 \Bigl[
\cos\theta \Bigl( 1 + 4 (h_0')^2 + 3 (h_0')^4 \Bigr)
\\&+ 3 h_0' h_0'' h_{1\eta}
- \Bigl(1+(h_0')^2\Bigr) h_{1\eta\eta}
\Bigr]
\\
&- \Bigl(1+(h_0')^2\Bigr)^2
\Bigl( h_1 + h_{1\theta\theta} \Bigr)
\Bigg\}.
\end{aligned}
\end{equation}

\begin{equation}
H_2(\theta,\eta)=H_2(\theta,\eta; h_0, h_1).
\end{equation}
\end{subequations}
The expression for $H_2$ is too complex to be included here, but appears in the Python files in the Supplementary Material.

The zeroth-order solution is the same mean curvature expression as for a straight fiber \cite{carrollAccurateMeasurementContact1976}. Next, at first order, the form of the curvature expression suggests a solution for
\begin{equation}
    h_1(\theta,\eta)=q_1(\eta)\cos\theta,
\end{equation}
 so that all $\theta$ dependence can be factored out. At second order, $H_2(\theta, \eta)$ is a more complicated expression. However, the form of the equation suggests a solution of the form
\begin{equation}
    h_2(\theta, \eta)=q_{20}(\eta)+q_{22}(\eta)\cos{2\theta}, \label{eq:h2decomp}
\end{equation}
again to factor out the $\theta$ dependence into a small number of modes. 


\subsection{Boundary conditions}
The overall drop satisfies symmetry conditions, contact line conditions, and a volume constraint. The symmetry condition in $\phi$ is
\begin{equation}
    \frac{\partial h}{\partial \phi}(\theta, \phi=0)=0,
\end{equation} and the symmetry conditions in $\theta$ are
\begin{equation}
    \frac{\partial h}{\partial \theta}(\theta=(0,\pi), \phi)=0.
\end{equation}

At the contact line defined by the function $\Phi_c(\theta)$, the drop makes contact with the fiber,
\begin{equation}
    h(\theta, \phi=\Phi_c(\theta))=1.
\end{equation} The unit normal of the fiber is given by
\begin{equation}
    \mathbf{n}_f=\{n_x,n_y,n_z\}=\{\cos\theta \cos \phi, \cos\theta\sin\phi, \sin\theta\}.
\end{equation}
Based on the local force balance at the contact line, the contact angle, $\alpha$, is constrained by the condition
\begin{equation}
    \mathbf{n}\cdot \mathbf{n}_f\rvert_{\phi=\Phi_c(\theta)}=\cos\alpha,
\end{equation}
where, more precisely,
\begin{equation}
    \begin{split}
        &\mathbf{n}\cdot \mathbf{n}_{f}\rvert_{\phi=\Phi(\theta)}=\\&\frac{ h \,\big(\epsilon^{-1} + h \cos\theta\big) }
     { \sqrt{ h^2 \Big( \big(\epsilon^{-1} + h \cos\theta\big)^2 + h_\phi^2 \Big) 
       + \big(\epsilon^{-1} + h \cos\theta\big)^2 h_\theta^2 } }.
    \end{split}
\end{equation}
Finally, the pressure drop, $K$, is exactly specified by the volume constraint on the drop volume $V$,
\begin{equation}
    V=2\int_{0}^{2\pi}\int_{0}^{\Phi(\theta)} \int_1^h r(\epsilon^{-1}+r\cos\theta) dr d\phi d\theta
\end{equation}
with $r$ as the radial extent from the inner torus centerline. The inner integral is evaluated as
\begin{equation}
    V=\frac{1}{3}\int_{0}^{2\pi}\int_{0}^{\Phi(\theta)} (3\epsilon^{-1}(h^2-1)+2(h^3-1)\cos\theta) d\phi d\theta.
\end{equation}
The remaining expression must be integrated numerically to arrive at the drop volume. Now, with all the boundary conditions and constraints properly formulated, they must be expanded in the perturbation series.

\subsubsection{Expanded boundary conditions}
As mentioned in the main text, it is appropriate to substitute in $\phi=\epsilon \eta$ since for extremely weak curvatures, the drop angular extent should scale with $\epsilon$.
With this substitution, the symmetry conditions become
\begin{equation}
    h_0^\prime(\eta=0)+\epsilon h_{1\eta}(\theta, \eta=0)+\epsilon^2 h_{2\eta}(\theta, \eta=0)=0
\end{equation}
\begin{equation}
    \epsilon h_{1\theta}(\theta=(0,\pi), \phi)+\epsilon^2 h_{2\theta}(\theta=(0,\pi), \phi)=0.
\end{equation}
The contact line $\Phi_c(\theta)$ is now cast in terms of the $\theta$ dependence of the functions $h_0(\eta)$, $h_1(\theta, \eta)$, and $h_2(\theta, \eta)$, with constants $L_0$, $L_1$, $L_{20}$, and $L_{22}$,
\begin{equation}
    \Phi_c(\theta)=\epsilon (L_0+\epsilon L_1 \cos(\theta)+\epsilon^2(L_{20}+L_{22}\cos2\theta)).
\end{equation}
The contact condition on the fiber boundary at the contact line can be expressed as a Taylor expansion around the base configuration, 
\begin{equation}
\begin{split}
        1&=h(\theta, \eta=\eta_c(\theta))\\
        &\approx h(\theta, \eta=L_0) \\&+\left(\epsilon L_1 \cos(\theta)+\epsilon^2(L_{20}+L_{22}\cos2\theta)\right) h_\eta(\theta, \eta=L_0)\\&+\frac{1}{2}\epsilon^2 L_1^2 \cos^2\theta h_{\eta\eta}(\theta, \eta=L_0)+\dots
\end{split}
\end{equation}
In terms of $h_0$, $h_1$, and $h_2$ evaluated at $\eta=L_0$, the above expression can be written up to second order as
\begin{equation}
\begin{split}
        &1=h_0+\epsilon\left[h_1+L_1\cos(\theta)h_0^\prime\right]\\&+\epsilon^2 \left[h_2+L_1\cos\theta h_{1\eta}\left(L_{20}+L_{22}\cos2\theta)\right)h_0'+\frac{1}{2}L_1^2\cos^2\theta h_0''\right].
\end{split}
\end{equation}

The contact angle condition requires more careful consideration. The expanded form of the contact angle takes the form
\begin{equation}
\begin{split}
    &\frac{1}{\sqrt{  1 + \big(h_0'(L_0)\big)^2  }}\\&+\epsilon \frac{  h_0'(L_0) \left( \cos\theta \, h_0(L_0) h_0'(L_0) - L_1 \cos\theta \, h_0''(L_0) - h_{1,\eta}(\theta,L_0) \right) }
{\left(  \left( 1 + \big(h_0'(L_0)\big)^2 \right) \right)^{3/2}}\\&+\epsilon^2\left(\dots\right)=\cos(\alpha)
\end{split}
\end{equation}
where the second-order term is omitted for brevity. This term is included in the Python files in the Supplementary Material.

Further, we can recast the volume constraint as 
\begin{equation}
\begin{split}
        &V=\frac{1}{3}\int_{0}^{2\pi}\int_{0}^{L_0+\epsilon L_1 \cos(\theta)+\epsilon^2(L_{20}+L_{22}\cos2\theta)} m(\theta,\eta)  d\eta d\theta
        \\& m(\theta,\eta)=3(h_0^2+2\epsilon h_0h_1+\epsilon^2(h_1^2+2h_0h_2)-1)\\&+2\epsilon(h_0^3+3h_0^2 h_1 \epsilon-1)\cos\theta.
\end{split}
\end{equation}
The volume correction due to curvature appears first at second order, 
\begin{equation}
    V=V_0+\epsilon^2 V_2+O\left (\epsilon^3\right)
    \label{V_correction}
\end{equation}
with the successive orders explictly defined by
\begin{equation}
    V_0=2\pi\int_{0}^{L_0} (h_0^2-1) d\eta
\end{equation}
and
\begin{equation}
    V_2= f_{21}+\int_0^{L_0}f_{20}(\eta)d\eta
\end{equation}
\begin{equation}
    f_{20}(\eta)=\pi {q_1}^2+4\pi h_0 q_{20}+2\pi h_0^2q_1
\end{equation}
\begin{equation}
\begin{split}
        f_{21}=&2\pi L_1 h_0(L_0)q_1(L_0)+\frac{2 \pi}{3} (h_0^3(L_0)-1) L_1\\&+2\pi L_{20}(h_0^2(L_0)-1)+\pi L_1^2 h_0(L_0) h_0'(L_0).
\end{split}
\end{equation}
These expressions make use of the Leibniz integral rule. To fully specify $K$, we set the total volume fixed including the corrections. This means that the value of $K=K^\ast(\epsilon)$ becomes implicitly $\epsilon$-dependent. 

Now that all terms have been collected for the boundary conditions, we can split them apart into specific boundary conditions for the perturbation expansion at successive order. We collect these expressions directly at each order in what follows.

\subsubsection{Boundary conditions: Leading order}
The boundary conditions can be cleanly expressed at zeroth order ($\epsilon^0$) for symmetry
\begin{equation}
    h_0'(\eta=0)=0,
\end{equation}
the contact line
\begin{equation}
    h_0(L_0)=1,
\end{equation}
and the contact angle
\begin{equation}
    h_0'(L_0)=-\tan(\alpha)
\end{equation}
constraints. 

\subsubsection{Boundary conditions: First order}
Here we make use of the decomposition of the first order correction,  $h_1(\theta,\phi)=q_1(\eta)\cos(\theta)$. The symmetry condition remains simply
\begin{equation}
   q_1^\prime(\eta=0)=0.\label{eq:q1BC1}
\end{equation}
The contact line condition becomes dependent on the constant $L_1$,
\begin{equation}
    L_1=-\frac{q_1(L_0)}{h_0^\prime(L_0)}=\frac{q_1(L_0)}{\tan\alpha}. \label{eq:L1def}
\end{equation}

The contact angle condition can be simplified to
\begin{equation}
    \left(   -\tan\alpha - L_1 \, h_0''(L_0) - q_1^\prime(L_0) \right)=0
\end{equation}
which can be combined with the identity from the leading order solution,
\begin{equation}
h_0''(L_0) ={\sec^2\alpha - K\,\sec^3\alpha}.
\end{equation}
Combining, we  can define an equation that specifies $L_1$:
\begin{equation}
    L_1=\frac{q_1^\prime(L_0)+\tan{\alpha}}{K\,\sec^3\alpha-\sec^2\alpha}
\end{equation}

Eliminating $L_1$ from the two equations, we get a Robin boundary condition for $q_1$
\begin{equation}q_1(L_0)=\frac{q_1^\prime(L_0)\sin\alpha\cos^2\alpha+\sin^2{\alpha}\cos\alpha}{K\,-\cos\alpha}.\label{eq:q1BC2}
\end{equation}
Together, (\ref{eq:q1BC1}) and (\ref{eq:q1BC2}) can be used as boundary conditions for $q_1(\eta)$. $L_1$ is defined by (\ref{eq:L1def}).

\subsubsection{Boundary conditions: Second order}

Again, we use the decomposition of the $\theta$ dependence for $h_2(\theta, \eta)$ from (\ref{eq:h2decomp}). From symmetry, we have again the simple expression
\begin{equation}
    q_{2i}'(\eta=0)=0,
\end{equation}
but the equations for the other conditions are much more complex. From the contact with the fiber condition, we get two equations, with constants $\omega_{2i}$.
\begin{equation}
    q_{2i}(L_0)=\gamma L_{2i}+\omega_{2i}
\end{equation}
From the contact angle condition, we get two boundary conditions with constants $\beta_{2i}$ and $\alpha_{2i}$,
\begin{equation}
    q_{2i}'(L_0)=\alpha_{2i}L_{2i}+\beta_{2i}.
\end{equation}

The two above conditions can be combined into one Robin boundary condition for each $q_{2i}$, with constants $\gamma_{2i}$ and $g_{2i}$,
\begin{equation}
    q_{2i}'(L_0)=\gamma_{2i}q_{2i}(L_0)+g_{2i}
\end{equation}
With this set of equations, we have enough information to solve for the functions $q_{2i}(\eta)$ from $\eta=0$ to $\eta=L_0$, and to solve for the constants $L_{2i}$. Of particular interest is to find $L_{20}$, which can explain how the interfacial areas and surface energy change with curvature at second order.

Now that we have formulated the sub-problems in the perturbation expansion, we can next explain the procedure needed to arrive at the solution for the drop shape.

\section{Leading-order solution}
This section provides a step-by-step solution to the leading order problem, with profile described implicitly by \ref{zeroth_order_solution}.  The leading-order equation is of the form
\begin{equation}
    2H_0(\eta) \;=\; \frac{ \left( 1 + (h_0')^2 - h_0 h_0'' \right)}
    { \, h_0 \, \big(1+(h_0')^2\big)^{3/2}}=K.
\end{equation}
We take $v=1/\sqrt{1+{h_0^\prime}^2}$, 
\begin{equation}
    \frac{v}{h_0 }+\frac{v^\prime}{h_0^\prime} =K,
\end{equation}
then multiply through by $h_0^\prime h_0$
\begin{equation}
    h_0^\prime v+h_0 v^\prime =K h_0^\prime h_0. 
\end{equation}
We integrate the expression once to get
\begin{equation}
   h_0 v=\frac{K}{2} h_0^2+C_{01}.
\end{equation}
With $v(L_0)=\cos(\alpha)$ and $h_0(L_0)=1$, we have:
\begin{equation}
    C_{01}=-\frac{K}{2}+\cos\alpha.
\end{equation}
From $v(0)=1$ and $h_0(0)=h_{0\mathrm{max}}$, we have:
\begin{equation}
    h_{0\mathrm{max}}=\frac{1+\sqrt{1-2KC_{01}}}{K}.
\end{equation}

We can then solve for $h_0^\prime$:
\begin{equation}
    h_0^\prime=-\sqrt{\frac{h_0^2}{\left(\frac{K}{2} h_0^2+C_{01}\right)^2}-1},
\end{equation}
where we have chosen the negative root since we are solving for positive $\eta$, or
\begin{equation}
    d\eta=-\frac{\left(\frac{K}{2}h_0^2+C_{01}\right)dh_0}{\sqrt{h_0^2-\left(\frac{K}{2}h_0^2+C_{01}\right)^2}}.
\end{equation}

The solution for $h_0(\eta)$ can then be written in implicit form,
\begin{equation}
\eta=\int_{h_0}^{h_{0\mathrm{max}}}\frac{\left(\frac{K}{2}h_0^2+C_{01}\right)dh_0}{\sqrt{h_0^2-\left(\frac{K}{2}h_0^2+C_{01}\right)^2}}.
\label{zeroth_order_solution}
\end{equation}
The value of $L_0$ is specified by
\begin{equation}
    L_0=\int_{1}^{h_{0\mathrm{max}}}\frac{\left(\frac{K}{2}h_0^2+C_{01}\right)dh_0}{\sqrt{h_0^2-\left(\frac{K}{2}h_0^2+C_{01}\right)^2}}.
\end{equation}
Finally, at this order, $K$ is specified by the volume constraint:
\begin{equation}
    V=2\pi \int_1^{h_{0\mathrm{max}}} \frac{\left(\frac{K}{2}h_0^2+C_{01}\right)(h_0^2-1)dh_0}{\sqrt{h_0^2-\left(\frac{K}{2}h_0^2+C_{01}\right)^2}}
\end{equation}
These solutions were discovered by Carroll \cite{carrollAccurateMeasurementContact1976} who expressed them in terms of elliptic integral functions.

\section{First-order correction}
This section provides a step-by-step solution of the first order correction. Again, the profile is given in integral form in (\ref{q1_solution}).  The differential equation defining the first-order correction is given by,
\begin{equation}
    H_1(\theta,\eta)=0,
\end{equation}
which gives the following ordinary differential equation for $q_1(\eta)$,
\begin{equation}
\begin{split}
       & q_1'' 
+ \left( \frac{h_0'}{h_0} - \frac{3 h_0' h_0''}{1+(h_0')^2} \right) q_1'
\\&+ \frac{ h_0\big((-2+(h_0')^2) h_0''\big) - \left(1+4(h_0')^2+3(h_0')^4\right) }{1+(h_0')^2} 
= 0.
\end{split}
\end{equation} This equation has the form
\begin{equation}
    q_1''+B(\eta)q_1'+C(\eta)=0,
\end{equation}
which is directly integrable,
\begin{equation}
\begin{split}
     &\exp\left(\int_0^{\eta^{\prime}} B(\eta^{\prime\prime}) d\eta^{\prime\prime}\right)q_1' \Bigg\rvert_0^\eta=\\&-\int_0^\eta C(\eta^\prime)\exp\left(\int_0^{\eta^\prime} B(\eta^{\prime\prime}) d\eta^{\prime\prime}\right)d\eta^\prime.
\end{split}
\end{equation}
We know from symmetry that $q_1^\prime(0)=0$, so that this simplifies to:
\begin{equation}
     q_1'(\eta)=-\exp\left(-\int_0^{\eta} B(\eta^{\prime\prime}) d\eta^{\prime\prime}\right)
     \times\int_0^\eta C(\eta^\prime)\exp\left(\int_0^{\eta^\prime} B(\eta^{\prime\prime}) d\eta^{\prime\prime}\right)d\eta^\prime
\end{equation}
and therefore, 
\begin{equation}
    q_1(\eta)-q_1(\eta=L_0)=\int_{L_0}^\eta q_1^\prime(\eta^*)d\eta^*.
\end{equation}
The above expression is a valid solution to the problem, but may be especially challenging to evaluate. The integration may be further simplified by transforming to integrals over $h_0$, as is shown next.

We can notice that $B(\eta)$ is in a convenient form,
\begin{equation}
    B(\eta)=\frac{d}{d\eta}\left[\ln\left(\frac{h_0}{(1+(h_0^\prime)^2)^{3/2}}\right)\right],
\end{equation}
such that
\begin{equation}
    \mu(\eta)=\exp\left(\int_0^{\eta} B(\eta^{\prime\prime}) d\eta^{\prime\prime}\right)=\frac{h_0}{h_{0\mathrm{max}}(1+(h_0^\prime)^2)^{3/2}}.
\end{equation}

Furthermore, the above expression and $C(\eta)$ can be explicitly related to $h_0(\eta)$ by substituting in $h_0^\prime$ and $h_0^{\prime\prime}$ from the leading order solution,
\begin{equation}
\begin{split}
        C(h_0(\eta))=&-1 - \frac{8 h_{0}^{2}}{\left( 2C_{01} + K h_{0}^{2} \right)^{2}}
\\&+ \frac{2 K h_{0}^{2} \left( 3 - \dfrac{4 h_{0}^{2}}{\left( 2C_{01} + K h_{0}^{2} \right)^{2}} \right)}
{\left| 2C_{01} + K h_{0}^{2} \right|},
\end{split}
\end{equation}
and 
\begin{equation}
    \mu(h_0(\eta))=\frac{\left( 2C_{01} + K h_{0}^{2} \right)^{3}}{8 h_{0\mathrm{max}}h_{0}^{2}}.
\end{equation}
Next, the integrals over $\eta$ can be reframed as integrals over $h_0$ by substituting in the expression for $d\eta$ from the leading order solution. If we define
\begin{equation}
    d\eta= w(h_0)dh_0,
\end{equation}
then the solution is
\begin{equation}
    q_1'(\eta)=\frac{1}{\mu(h_0)}\int^{h_{0\mathrm{max}}}_{h_0} C(h_0) w(h_0)\mu(h_0)dh_0
\end{equation}
with
\begin{equation}
    q_1(h_0)-q_1(\eta=L_0)=\int_{1}^{h_0} q_1^\prime(h_0^*)w(h_0^*)dh_0^*
\label{q1_solution}
\end{equation}
The value of $q_1(\eta=L_0)$ is specified by the boundary condition (\ref{eq:q1BC2}). The last piece we need is to calculate $L_1$. From the boundary conditions at the contact line, we have
\begin{equation}
    L_1=-\frac{q_1(L_0)}{h_0^\prime(L_0)}=\frac{q_1(L_0)}{\tan(\alpha)}.
\end{equation}

\subsection{Note on singular point at first order}
There is a singular point that occurs when $h''(L_0)=0$, corresponding to the transition from the barrel to the clamshell shape. This criterion also corresponds to $K=\cos{\alpha}$.

\section{Second-order correction}
The second-order correction is much more complex algebraically. For that reason, we mainly outline the equations symbolically here, with the full expressions provided as part of the Python files in the Supplementary Material. The second-order problem corresponds to
\begin{equation}
    H_2(\theta, \eta)=0.
\end{equation}
With the following substitution,
\begin{equation}
    h_2(\theta, \eta)=q_{20}(\eta)+q_{22}(\eta)\cos2\theta
\end{equation}
we get two independent ordinary differential equations of the form
\begin{equation}
    q_{2i}''+B(\eta)q_{2i}'+B_{2i}(\eta) q_{2i}+C_{2i}(\eta)=0
\end{equation}
where $B(\eta)$ is identical to the first-order correction definition, and $B_{2i}(\eta)$ and $C_{2i}(\eta)$ are (complicated) expressions that involve only quantities calculated at previous orders of corrections.

\subsection{Simplifying}
\subsubsection{Solving for $q_{20}$}
The non-constant coefficients for the differential equation describing $q_{20}(\eta)$ take the form, 
\begin{subequations}
\begin{equation}
    B(\eta)
= h_0'(\eta)\left(\frac{1}{h_0(\eta)}-\frac{3\,h_0''(\eta)}{1+\big(h_0'(\eta)\big)^2}\right),
\end{equation}
\begin{equation}
    B_{20}(\eta)
= \frac{1+\big(h_0'(\eta)\big)^2}{\big(h_0(\eta)\big)^2},
\end{equation}
\begin{equation}
    C_{20}(\eta)=C_{20}(h_0(\eta), q_1(\eta)).
\end{equation}
\end{subequations}
The expression for $C_{20}(\eta)$ is a complicated function of $h_0$ and $q_1$, provided in the Python files in the Supplementary Materials. 

The corresponding boundary conditions are
\begin{subequations}
    \begin{equation}
        q_{20}'(0)=0
    \end{equation}
    \begin{equation}
        q_{20}(L_0) = -L_{20}\,h_0'(L_0) - \frac{1}{4} L_1\!\left(2\,q'(L_0) + L_1 h_0''(L_0)\right) 
    \end{equation}
    \begin{equation}
        q_{20}'(L_0)=\alpha_{20}L_{20}+\beta_{20},
    \end{equation}
\end{subequations}
with constants 
\begin{subequations}
    \begin{equation}
        \alpha_{20}=-h_0''(L_0)
    \end{equation}
    \begin{equation}
    \beta_{20}=-\frac{1}{4} L_{1} \left( 2 q_{1}''(L_{0}) + L_{1}\left( -\tan(\alpha) + h_{0}^{(3)}(L_{0}) \right) \right)
\end{equation}
\end{subequations}

\subsubsection{Solving for $q_{22}$}

The non-constant coefficients for the differential equation describing $q_{22}(\eta)$ take the form, 
\begin{subequations}
    \begin{equation}
        B(\eta)
= h_0'(\eta)\left(\frac{1}{h_0(\eta)}-\frac{3\,h_0''(\eta)}{1+\big(h_0'(\eta)\big)^2}\right),
    \end{equation}
    \begin{equation}
        B_{22}(\eta)
= -\,\frac{3\left(1+\big(h_0'(\eta)\big)^2\right)}{\big(h_0(\eta)\big)^2},
    \end{equation}
    \begin{equation}
        C_{22}(\eta)=C_{22}(h_0(\eta), q_1(\eta)).
    \end{equation}
\end{subequations}
The expression for $C_{22}(\eta)$ is a complicated function of $h_0$ and $q_1$, provided in the Python files in the Supplementary Materials. 

The corresponding boundary conditions are
\begin{subequations}
\begin{equation}
    q_{22}'(0)=0
\end{equation}
    \begin{equation}
        q_{22}(L_0) = -L_{22}\,h_0'(L_0) - \frac{1}{4} L_1\!\left(2\,q'(L_0) + L_1 h_0''(L_0)\right) 
    \end{equation}
    \begin{equation}
        q_{22}'(L_0)=\alpha_{22}L_{22}+\beta_{22}, 
    \end{equation}
\end{subequations}
with constants
\begin{subequations}\
\begin{equation}
    \alpha_{22}=-h_0''(L_0)
\end{equation}
\begin{equation}
    \beta_{22}=-\frac{1}{4} L_{1} \left( 2 q_{1}''(L_{0}) + L_{1}\left( \tan(\alpha) + h_{0}^{(3)}(L_{0}) \right) \right).
\end{equation}
\end{subequations}

\newpage

\section{Calculating the contact surface area}
The purpose of finding the second-order correction to the shape is to enable calculation of the area change with respect to fiber curvature, which appears first at $O(\epsilon^2)$. In the following, we calculate the area change at each order, decomposed into the solid-liquid surface area, $S_{SL}$, and the liquid-gas surface area, $S_{LG}$. 
\subsection{Solid-liquid surface area}
The solid-liquid surface area is defined by integrating over the fiber surface, 
\begin{equation}
S_{SL}=2\int_0^{2\pi}\int_0^{\Phi_c(\theta)}(\epsilon^{-1}+\cos(\theta))d\phi d\theta
\end{equation}

Next, we substitute $\phi=\epsilon \eta$ and $\Phi_c(\theta)=\epsilon (L_0+\epsilon L_1 \cos(\theta)+\epsilon^2 (L_{20}+L_{22}\cos2\theta))$. Take the variable $\eta= \phi/\epsilon$

\begin{equation}
\begin{split}
    S_{SL}&=2\int_0^{2\pi}(1+\epsilon \cos(\theta))\Phi_c(\theta)\epsilon^{-1} d\theta
    \\&=2\int_0^{2\pi}\Big[L_0+\epsilon (L_1+L_0) \cos(\theta)\\&+\epsilon^2 (L_{20}+L_{22}\cos2\theta+L_1 \cos^2\theta\Big] d\theta
    \\&=4\pi L_0+2\pi \epsilon^2 (L_1+2L_{20})+ O(\epsilon^3).
\end{split}
\end{equation}
Due to the symmetries of the contact line corrections, the first appearance of the area change due to curvature appears at $O(\epsilon^2)$.

\subsection{Liquid-gas surface area}

The liquid gas surface area is no longer a coordinate surface in the radial coordinate from the fiber centerline, $r$. Therefore, we need to compute the area consistent with the parametric surface,
\begin{equation}
    S_{LG}= 2\int_0^{2\pi}\int_0^{\Phi(\theta)}|\mathbf{r_\theta}\wedge \mathbf{r}_\phi|d\phi d\theta, 
\end{equation}
or in terms of $\eta$,
\begin{equation}
    S_{LG}= 2\int_0^{2\pi}\int_0^{\eta_c(\theta)} s(\theta,\eta) d\eta d\theta,
\end{equation}
with $s=\epsilon|\mathbf{r_\theta}\wedge \mathbf{r}_\phi|$.

We can decompose the area integrals as
\begin{subequations}
\begin{equation}
    S_{LG}=S_{LG0}+\epsilon S_{LG1}+\epsilon^2S_{LG2}+O(\epsilon^3),
\end{equation}
and the integrand as
    \begin{equation}
    s=s_0(\eta)+\epsilon s_1(\theta, \eta)+\epsilon^2 s_2(\theta,\eta)+O(\epsilon^3).
\end{equation}
The different contributions to the integrand are expanded to read, 
\begin{equation}
    s_0(\eta)= h_{0}(\eta)\,\sqrt{1 + \left(h_{0}'(\eta)\right)^{2}}
\end{equation}
\begin{equation}
\begin{split}
        s_1(\theta,\eta)=& s_{11}(\eta)\cos\theta\\=&\frac{ \cos(\theta)\,\Bigl( h_{0}^{2} 
+ q_{1}\,\bigl(1 + (h_{0}')^{2}\bigr) 
+ h_{0}\,h_{0}'\,q_{1}' \Bigr) }
{ \sqrt{\,1 + (h_{0}')^{2}\,} }
\end{split}
\end{equation}
\begin{equation}
    s_2(\theta, \eta)=s_{20}(\eta)+s_{22}(\eta)\cos(2\theta)
\end{equation}
\begin{equation}
s_{20}=s_{20}(h_0, q_1, q_{20}) 
\end{equation}
\begin{equation}
s_{22}= s_{22}(h_0, q_1, q_{22}) 
\end{equation}
\end{subequations}
The expressions for $s_{20}$ and $s_{22}$ are complicated and are included in the Python files in the Supplementary Materials.

In order to have all variables only specified in terms of their value at $L_0$, the integral can be written in the expanded form
\begin{equation}
    S_{LG}= 2\int_0^{2\pi}\left[\delta\eta_c s(L_0)+\frac{1}{2}\delta\eta_c^2 \frac{\partial s}{\partial \eta}(L_0)+\int_0^{L_0} s d\eta\right] d\theta
\end{equation}
with $\delta\eta_c=\epsilon L_1 \cos\theta+\epsilon^2(L_{20}+L_{22}\cos2\theta)$

The symmetry in $\theta$ allows for significant simplifications, to the form, 
\begin{subequations}
    \begin{equation}
    S_{LG0}=4\pi\int_0^{L_0} s_0(\eta)d\eta,
\end{equation}
\begin{equation}
    S_{LG1}=0,
\end{equation}
   \begin{equation}
   \begin{split}
       S_{LG2}=&2\pi L_1 s_{11}(L_0)+4\pi L_{20}s_0(L_0)\\&+\pi L_1^2s_0'(L_0)+4\pi\int_0^{L_0} s_{20}(\eta)d\eta.
   \end{split}
\end{equation}
\end{subequations}





\subsection{Interfacial energy}

The interfacial energy is then calculated using the corrections up to second order
\begin{equation}
     U= U_0+\epsilon^2 U_2+O(\epsilon^3).
\end{equation}
The energy can be calculated by adding the difference of surface energy from the solid-liquid contact and the  liquid-gas interfacial area,
\begin{equation}
    U_2= 2\pi (\gamma_{SL}-\gamma_{SG})(L_1+2L_{20})+\gamma_{LG} S_{LG2}.
\end{equation}
Using Young's equation, this can be in terms of only the liquid-gas surface tension, 
\begin{equation}
    U_2= -2\pi \gamma_{LG}\cos\alpha(L_1+2L_{20})+\gamma_{LG} S_{LG2}.
\end{equation}

\section{Surface Evolver Calculations}
\label{app:surface_evolver}
\subsection{Energy Minimization Procedure}
\begin{figure*}
    \centering
    \includegraphics[width=\linewidth]{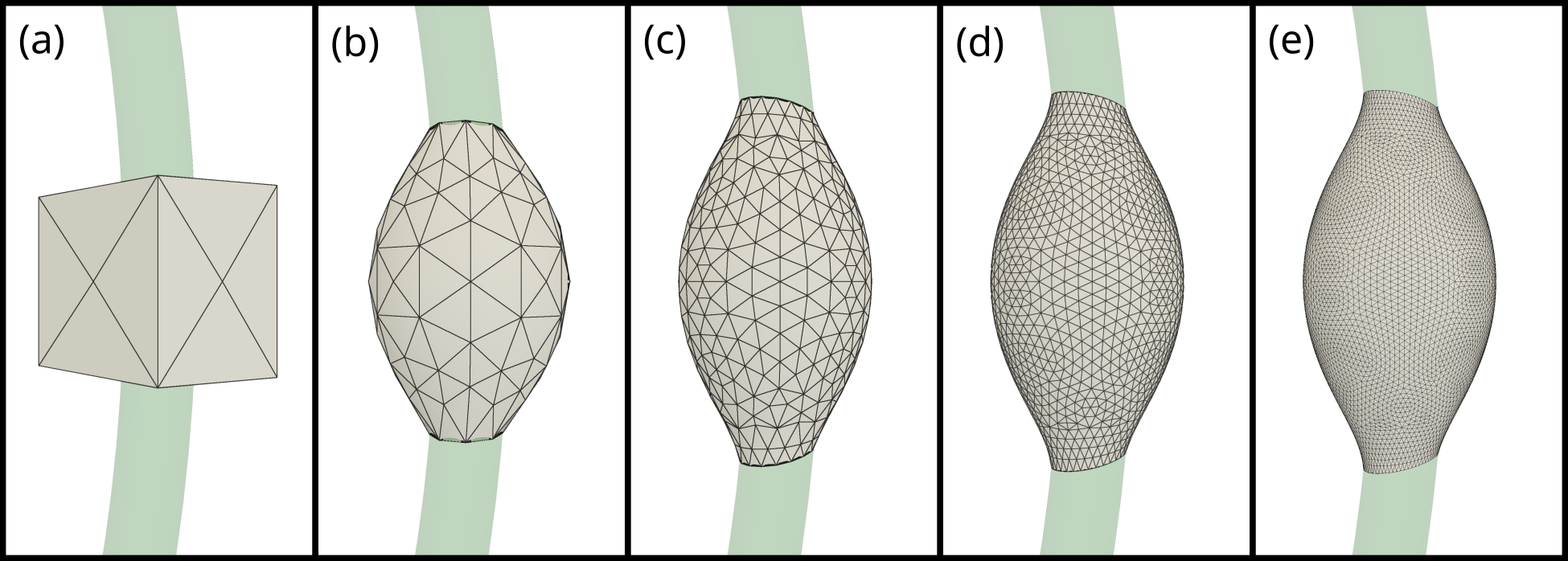}
    \caption{Energy minimization using Surface Evolver showing mesh refinement and gradient descent process for a drop on a fiber with $V=100$, $\epsilon = 0.02$ and $\alpha = 10^\circ$. The view is along the $z$-axis, and the fiber is shown in green. The panels show the mesh at (a) initialization; (b) after the first mesh refinement (level 0); and at the converged end of each subsequent refinement level: (c) level 1, (d) level 2, and (e) level 3.}
    \label{fig:seprocess}
\end{figure*}

Surface Evolver minimizes energy using a series of mesh refinements, gradient descent iterations, and mesh grooming operations. Figure \ref{fig:seprocess} shows the typical energy minimization process. In the calculations for this paper, the free surface of the drop is initialized as a tube with 48 triangular facets. During mesh refinement, every triangle is split into four smaller triangles by introducing additional vertices at the midpoints of its edges and connecting the midpoints with new edges. As the surface evolves, its mesh may become distorted and develop triangles with high aspect ratios or widely differing sizes. To mitigate this issue, the mesh was groomed at regular stages of the calculation using vertex averaging (Laplacian smoothing), equiangulation (edge flipping) and, in the first refinement level only, local refinement by edge splitting. At times, short edges were removed (edge collapse) when energy minimization stalled.

In total, the initial mesh was refined four times. Tab. \ref{tab:mesh} shows the number of facets at each level of refinement. Level 0 consisted of a coarse mesh produced by the first refinement, and only a brief relaxation of the mesh was conducted at this level. Subsequent refinements produced levels 1, 2 and 3. At these levels, the energy was minimized by gradient descent in blocks of 100 iterations. A level was considered converged when, over two consecutive blocks, the relative changes in the drop's length and energy were below $2\times10^{-4}$ and $2\times10^{-5}$, respectively. The length is defined as the distance, measured along the fiber's centerline, between the mean positions of the two contact lines.

\begin{table}[]
  \setlength{\tabcolsep}{12pt}
\begin{tabular}{lccccc}
\hline
\textbf{Refinement level} & Initial & 0 & 1 & 2 & 3 \\ \hline
\textbf{Facet count} & 48      & 192     & 768     & 3,072   & 12,288 
\\ \hline
\end{tabular}
\caption{Facet counts at each mesh refinement level. The counts for levels 1 to 3 are nominal--- mesh grooming operations such as edge collapse (rare) and edge splitting (at level 1 only) may introduce differences.}
\label{tab:mesh}
\end{table}

\subsection{Verification on a straight fiber}
\begin{figure*}[t]
    \centering
    \includegraphics[width=\linewidth]{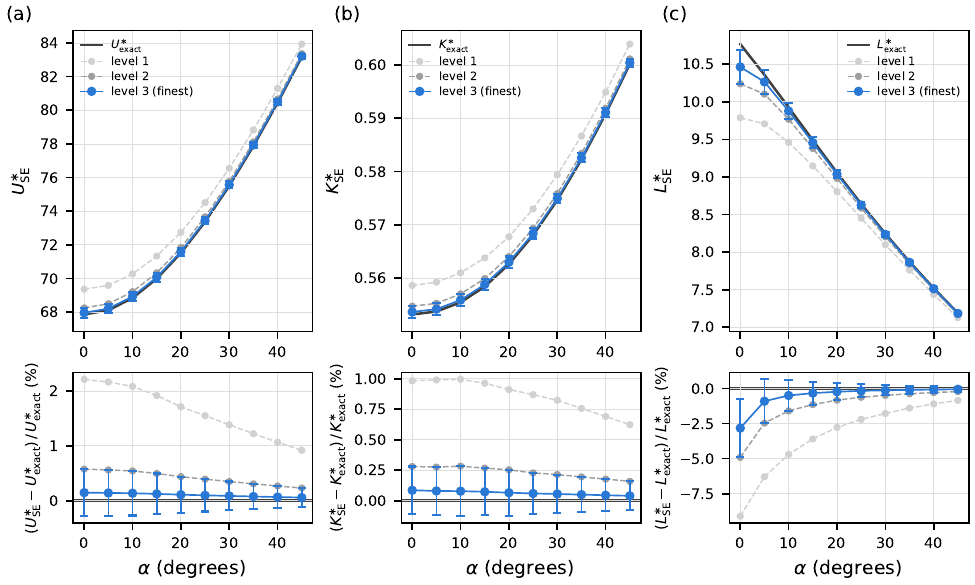}
    \caption{Comparison of values of (a) energy $U^\ast$, (b) pressure $K^\ast$, and (c) drop length, $L^\ast$ from Surface Evolver simulations with exact values from theory for an equilibrium barrel drop of volume V = 100 on a cylindrical fiber \cite{carrollAccurateMeasurementContact1976} for contact angles between $\alpha = 0^\circ$ and $\alpha = 45^\circ$ . Simulation values for each refinement level are shown. The top row compares absolute values for each of the quantities, and the bottom rows show the relative error of the values at each mesh refinement level compared with the exact value. The difference between levels 2 and 3 is used as the size of the error bar.}
    \label{fig:theory_comp}
\end{figure*}

Equilibrium shapes found via Surface Evolver were validated by calculating the equilibrium shapes of barrel drops on cylindrical fibers and comparing their properties with exact values from theory \cite{carrollAccurateMeasurementContact1976}. Fig. \ref{fig:theory_comp} shows comparisons between theory and Surface Evolver simulations of surface energy, drop length, and pressure for barrel drops with a volume V = 100 and contact angles $\alpha$ ranging from $0^\circ$ to $45^\circ$. We observe excellent agreement in the energy and pressure between the exact solution and the simulations at mesh refinement level 3, with errors less than 0.2\% for the energy and 0.1\% for the pressure.

The drop lengths in simulations approach the theoretical values from below, because the drop is initialized at half the theoretical drop length and spreads outwards to its equilibrium length. For $\alpha \geq 10^\circ$, the drop length at mesh refinement level 3 agrees with the exact solution to within 0.5\%. The relative error increases up to approximately 3\% at low contact angles due to (1) the shallow angle between the free surface and the fiber, which amplifies small errors in surface height to large errors in the contact-line position along the fiber; and (2) the weak dependence of the energy on the contact-line position near equilibrium. The rate of convergence of these quantities is discussed in the subsequent section.

\subsection{Convergence}
\begin{figure}
    \centering
    \includegraphics[width=\linewidth]{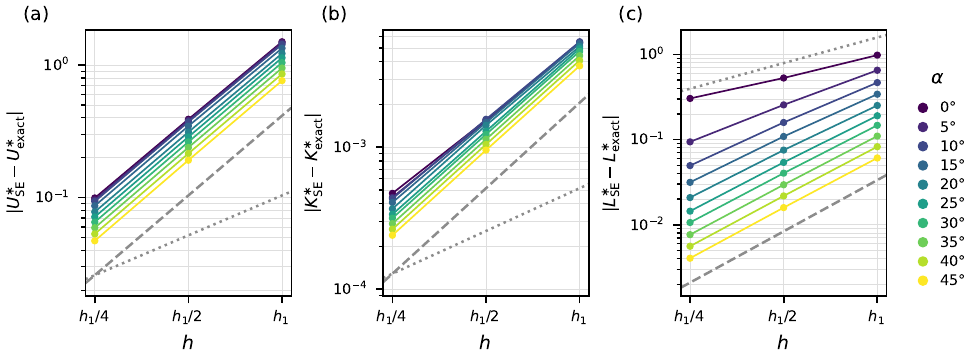}
    \caption{Convergence of the equilibrium barrel drop of volume $V = 100$ on a straight cylindrical fiber at contact angles $\alpha$ ranging from $0^\circ$ to $45^\circ$ with successive mesh refinement. Absolute errors relative to the exact solution in (a) energy $U^\ast$, (b) pressure $K^\ast$, and (c) drop length $L^\ast$ are plotted as a function of the nominal mesh size $h$ of each refinement level, where $h_1 = 0.86$ is the mean longest edge length at level 1 and each refinement halves the edge length. Gray dashed and dotted lines indicate slopes of 2 and 1, respectively.}
    \label{fig:cyl_conv}
\end{figure}
The convergence toward exact values of the energy, pressure, and drop length of an equilibrium barrel drop on a straight cylindrical fiber with decreasing mesh size is shown in Fig.~\ref{fig:cyl_conv}. The energy and pressure converge at approximately second order in the mesh size; the mean fitted slopes over all three levels are 1.99 and 1.90, respectively, for the contact angles studied. Second-order convergence is expected for the energy, since the error arises from how flat triangular facets cut across a curved surface. The maximum distance between a facet and the curved surface it is approximating is proportional to $h^2$, which gives rise to total errors in the area and volume of the same order. The pressure is computed as the Lagrange multiplier of the volume constraint, $K^\ast = \partial U^\ast/\partial V^\ast$. The second-order convergence in the energy leads to a second-order pressure error, provided the discretization error does not change abruptly with drop volume.

The convergence of the drop length depends on the contact angle; the fitted slope decreases from 1.95 (close to second order) at $\alpha = 45^\circ$ to 0.84 (close to first order) at $\alpha = 0^\circ$.  Near the contact line, the height of the free surface increases as a function of the distance from the contact line. In a Taylor series expansion of the surface height in the distance along the fiber, the linear term is proportional to $\tan \alpha$. As $\alpha$ approaches $0^\circ$, the quadratic term begins to dominate. Since the error in the surface height is second order in $h$, the resulting displacement of the contact line is second-order in $h$ when the linear term dominates. When the quadratic term dominates, the displacement of the contact line is first order in $h$. Thus, we expect a transition from second-order convergence to first-order convergence in the drop length error as the contact angle decreases to $\alpha = 0^\circ$, as observed in Fig.~\ref{fig:cyl_conv}.

\begin{figure}
    \centering
    \includegraphics[width=\linewidth]{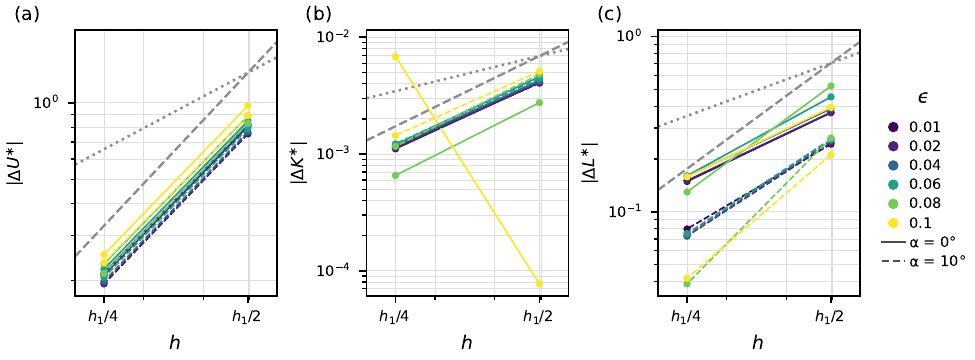}
    \caption{Convergence of the equilibrium barrel drop of volume $V = 100$ on a toroidal fiber with curvatures $\epsilon$ ranging from 0.01 to 0.10, indicated by different colors, at contact angles $\alpha = 0^\circ$ (solid lines) and $\alpha = 10^\circ$ (dashed lines), with successive mesh refinement. Absolute differences between converged values at successive refinement levels of the (a) energy $U^\ast$, (b) pressure $K^\ast$, and (c) drop length $L^\ast$ are plotted as a function of the nominal mesh size $h$ of the finer level, where $h_1 = 0.99$ is the mean longest edge length at level 1 and each refinement halves the edge length. Gray dashed and dotted lines indicate slopes of 2 and 1, respectively. The pressure at $\alpha = 0^\circ$, $\epsilon = 0.10$ converges in an irregular manner (see text).}
    \label{fig:torus_conv}
\end{figure}
Exact theoretical values are not available for the barrel drop on a toroidal fiber, so the absolute differences between converged values at successive levels of refinement are used to examine convergence with respect to the mesh size, as shown in Fig. \ref{fig:torus_conv}. In general, we observe second-order convergence with the mesh size as expected, with the exception of the pressure for $\alpha = 0^\circ$ and $\epsilon = 0.10$. This point occurs at both the smallest contact angle and the largest fiber curvature, each of which leads to challenges in obtaining convergent simulations. This irregular convergence indicates that the energy landscape may be sensitive to the volume of the drop. Indeed, examining the drop shape in the perturbation solution and in the numerics at this point reveals that the barrel drop is on the verge of pinching off and becoming a clamshell (see Supplementary Material), so small discretization errors in shape and energy, in conjunction with the volume constraint, may lead to considerable changes in the drop morphology that give rise to the irregularity. The clamshell transition is discussed further in the next subsection.

\begin{figure}
    \centering
    \includegraphics{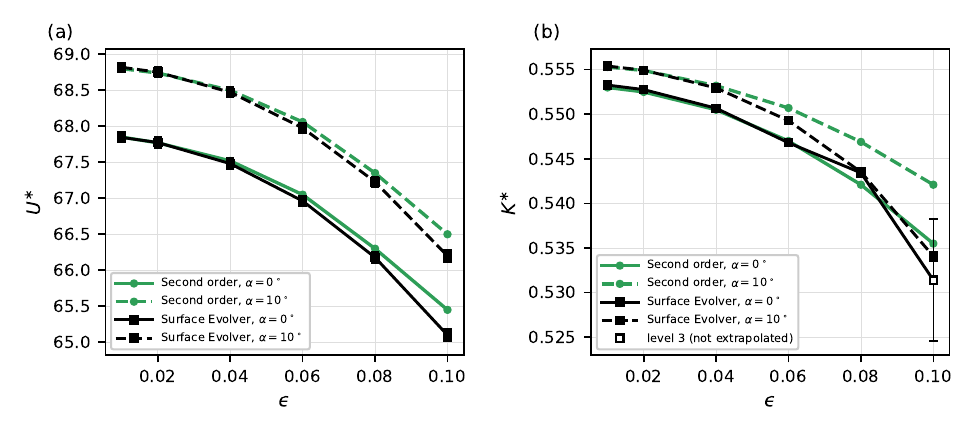}
    \caption{Extrapolated (a) energy $U^\ast$ and (b) pressure $K^\ast$ as functions of fiber curvature $\epsilon$, compared with the perturbation solution up to second order. An open square showing the level-3 value is used for the pressure at $\alpha = 0^\circ$ and $\epsilon = 0.10$ because the extrapolation is unreliable due to irregular convergence behavior with decreasing mesh size.}
    \label{fig:extrap}
\end{figure}

Since the energy and pressure converge at approximately second order, their values at infinite resolution (zero mesh size) can be estimated by extrapolation from the two finest levels of mesh refinement~\cite{richardson1927viii,roache1994perspective}, as shown in Fig. \ref{fig:extrap}. The pressure at $\alpha = 0^\circ$ and $\epsilon = 0.10$ converges irregularly as discussed, so the extrapolated value is unreliable, and the level-3 value is shown instead. We observe that at small values of $\epsilon$, the extrapolation reduces the difference relative to the perturbation solution, as expected.

\subsection{Clamshell Transition}
\begin{figure}
    \centering
    \includegraphics[width=\linewidth]{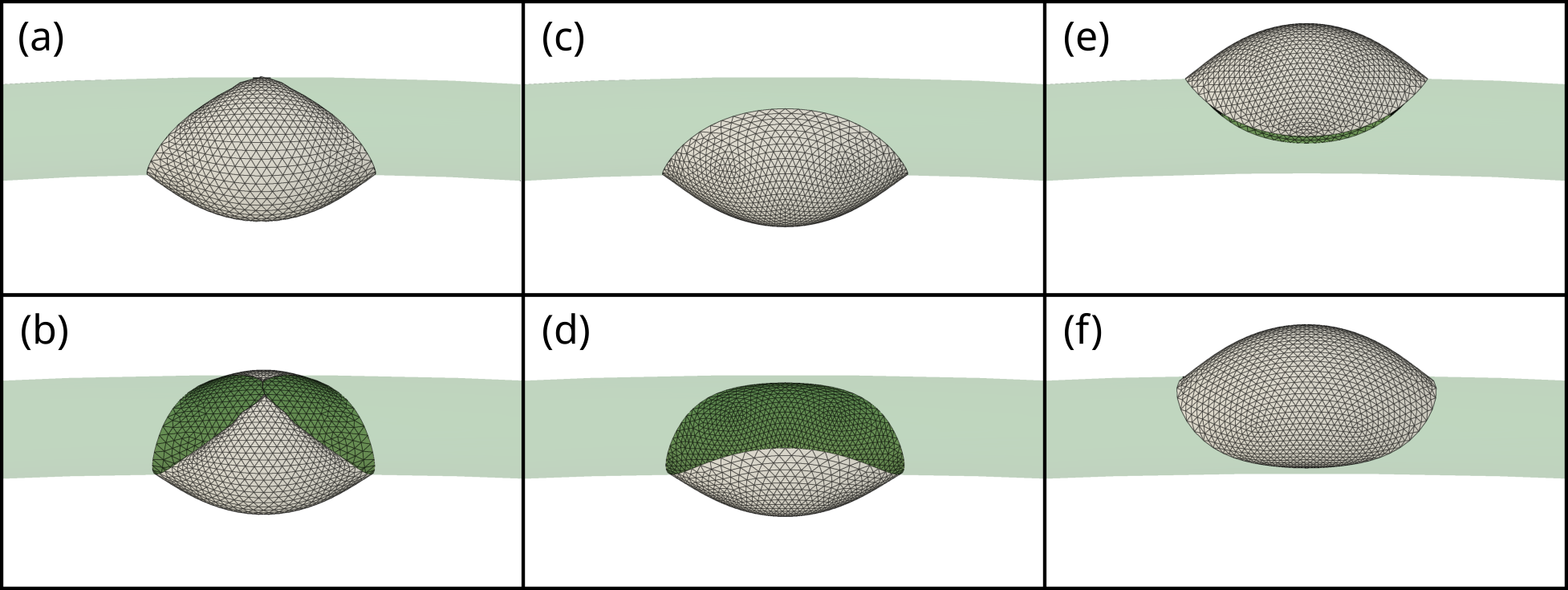}
    \caption{Drops on toroidal fibers at $V = 10$, $\alpha = 35^\circ$ and $\epsilon = 0.01$ from Surface Evolver: (a-b) pinched barrel, (c-d) interior clamshell, (e-f) exterior clamshell. In panels (a), (c), and (e), the view is along the $z$-axis. In panels (b), (d), and (f), the view is angled to show the exterior of the torus. The fiber is shown in green, and it is translucent, so the part of the free surface behind it is visible (dark green). The energies corresponding to these geometries are listed in table \ref{tab:clam}.}
    \label{fig:clamshell}
\end{figure}
\begin{table}[]
  \setlength{\tabcolsep}{12pt}
\begin{tabular}{lccc}
\hline
\textbf{Geometry} & Pinched barrel (interior) & Clamshell (interior) & Clamshell (exterior) \\ \hline
\textbf{Energy} & 13.2621 & 13.0237 & 13.1280 \\ \hline
\end{tabular}
\caption{Energies at $V = 10$, $\alpha = 35^\circ$ and $\epsilon = 0.01$ from Surface Evolver, at mesh refinement level 2, for the barrel, which pinches on the exterior of the torus, and for clamshells on the interior and exterior of the torus. The energy minimization for the barrel was stopped at this mesh refinement level due to the occurrence of the clamshell transition, and the energy of the pinched configuration is reported. These geometries are shown in figure \ref{fig:clamshell}.}
\label{tab:clam}
\end{table}
Surface Evolver can also be used to identify transitions between barrels and clamshells (for example, see \cite{chouEquilibriumPhaseDiagram2011}) at small volumes and large contact angles. The transition from a barrel configuration to a clamshell configuration can be identified by a wetted band between the contact lines on one side of the fiber that continually narrows under refinement and iteration instead of converging to a finite width; it may even close completely if the energy minimization routine is allowed to take large steps when reshaping the free surface during gradient descent. The outcome of the barrel-to-clamshell transition for a drop on a toroidal fiber at $\epsilon = 0.01$, $\alpha = 35^\circ$, $V = 10$ is shown in Fig.~\ref{fig:clamshell}(a-b). The barrel configuration is unstable for this combination of contact angle and volume even for a cylindrical fiber \cite{chouEquilibriumPhaseDiagram2011,mchaleShapeStabilitySmall2001}; however, a barrel configuration can persist in a simulation in the absence of off-axis perturbations. The curvature of the toroidal fiber breaks symmetry, allowing the geometry to depart from the barrel during energy minimization and converge toward a clamshell that is located on the inner side of the torus. The symmetry-breaking appears to induce a preferred direction for the clamshell, in contrast to the cylindrical case, in which the clamshell location would be arbitrary.

The resulting mesh is limited by the topology of the initial geometry, and consequently it does not reflect the true equilibrium shape of the clamshell and features two unphysical cusps in the contact line at either end of the collapsed wetted band. The interior clamshell can be computed directly using an initial mesh shaped like a half-tube on the inside of the torus (see Fig.~\ref{fig:clamshell}(c-d)), in which case its contact line is a single smooth loop. The energies of the pinched barrel and interior clamshell are reported in Tab. \ref{tab:clam}. The energy of the interior clamshell is lower than that of the pinched barrel, indicating that the barrel, being fully wrapped around the fiber, was hindered in its approach to equilibrium by its topology.

Flipping the location of the tube produces an exterior clamshell (see Fig.~\ref{fig:clamshell}(e-f)). For this parameter combination, both interior and exterior clamshells appear stable: each converged at both refinement levels, with an open slit and a smooth contact line. However, the interior clamshell has the lower energy, which is consistent with the barrel pinching on the exterior of the torus and approaching an interior clamshell configuration. It is also consistent with the deflection of barrel drops toward the center of the radius of curvature of the torus for the parameters studied here (see Fig.~\ref{fig:surf_evolv} and Supplementary Material). 

\section{Experimental Data Analysis}

For each drop, microscopy resulted in a two-channel $z$-stack image. The first channel was a brightfield image showing both the oil drop and the metal wire, and the second channel was a fluorescent image showing only the dyed oil drop. The $z$-stack allowed for visualization of different cross-sections of the drop on the wire. Python software along with the OpenCV cv2 computer vision package (https://pypi.org/project/opencv-python/) was used to analyze the images and obtain the drop shape profile, drop volume, wire radius, and wire curvature. 

\begin{figure*}[htbp!]
    \centering
    \includegraphics[width=.9\linewidth]{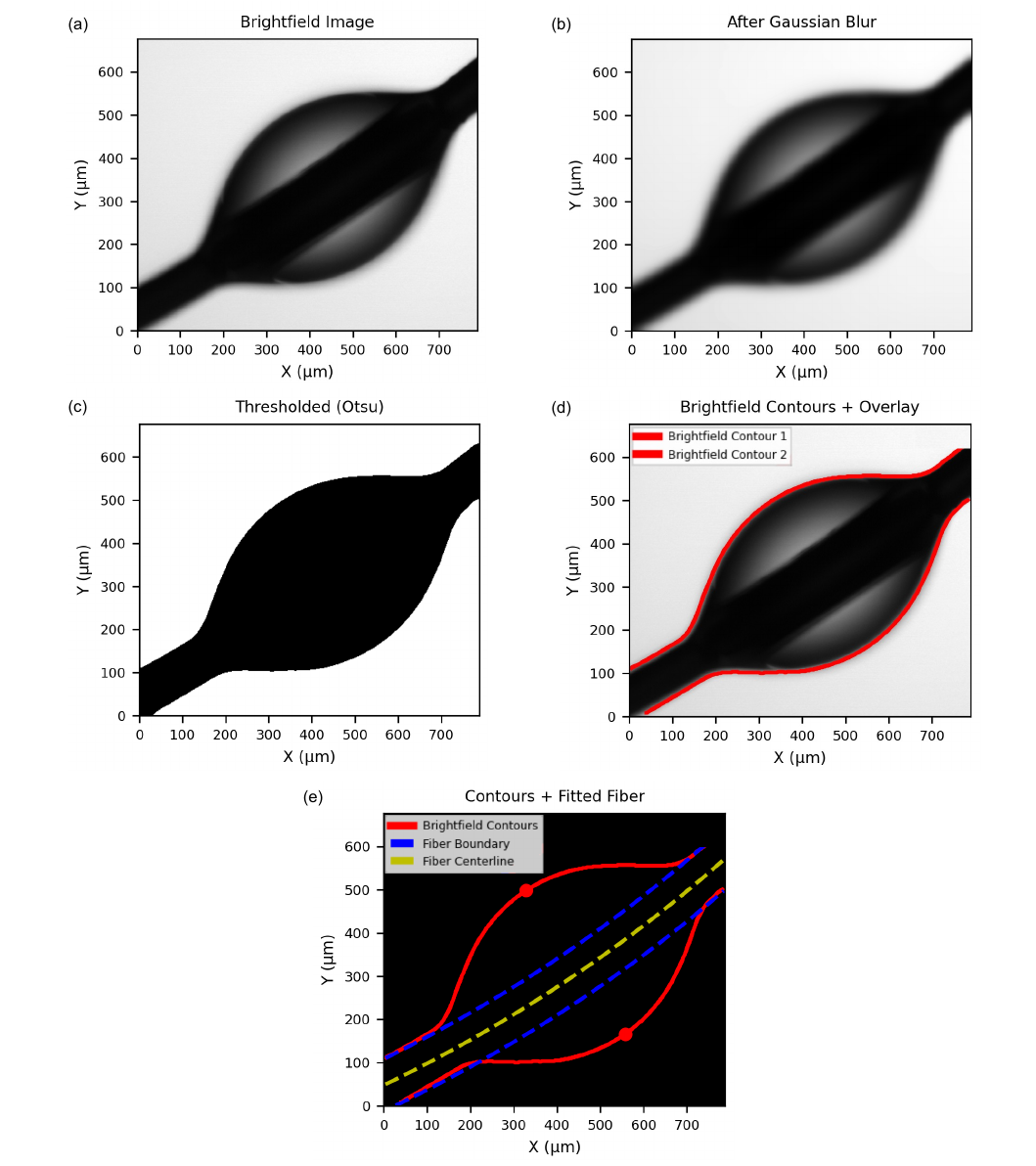}
            \caption{Extraction of the drop profile and wire geometry from the $z=0$ brightfield image. (a)~Brightfield image of the drop on the wire. (b) A Gaussian blur reduces noise. (c) Otsu thresholding gives a binary image. (d) Contours (red) of the drop--wire outline are extracted and overlaid on the brightfield image. (e) Concentric circles fit to the inner and outer boundaries of the bare-wire contours give the wire boundaries (blue dashed) and a third concentric circle whose radius is the mean of the radii of the first two circles provides the wire centerline (yellow dashed). The remaining contours (red) gives the drop shape profile, and dots mark their centers.}
    \label{fig:drop_profile_extraction}
\end{figure*}

In line with the coordinate system outlined earlier, $z$ points in the direction orthogonal to the plane of the curved wire, and the $z$-plane containing the centerline of the wire is defined as $z=0$. The brightfield image in the $z=0$ plane (Fig.~\ref{fig:drop_profile_extraction}a) was used to identify the wire boundaries and obtain the $z=0$ plane shape profile of the drop. To do this, a Gaussian blur (Fig.~\ref{fig:drop_profile_extraction}b), followed by Otsu binary thresholding (Fig.~\ref{fig:drop_profile_extraction}c), and contour detection (Fig.~\ref{fig:drop_profile_extraction}d) was performed. Two independent circles were fit (via least squares) to the portions of the contours corresponding to the inner and outer boundaries of the wire. The centers of these circles were then averaged to obtain a common center. Using the common center, two circles were fit once again to the portions of the contours corresponding to the inner and outer boundaries of the wire (Fig.~\ref{fig:drop_profile_extraction}e). This yielded two radii, whose difference gave the wire diameter. A third concentric circle whose
radius was the mean of the radii of the first two circles traces the wire centerline. The radius of the third circle is used as the radius of curvature of the wire. Contour detection also allowed the $z=0$ plane drop shape profile to be traced directly.

To calculate the drop volume, the fluorescent $z$-stack image of the drop was utilized. Percentile-based thresholding allowed for the fluorescent signal to be enhanced. Starting at the $z=0$ plane and scanning through the $z$-stack in the direction facing the camera until there was negligible fluorescent signal allowed for the end-plane defining the physical edge of the drop to be found. The set of images between the $z=0$ plane and the end-plane corresponds to half the drop. On each image in this set, a Gaussian blur, followed by Otsu binary thresholding, and contour detection was performed. This allowed for the outline of the drop in each plane to be traced, and based on this, a fluid area per plane was computed. In planes where the wire intersected with the drop (like the $z=0$ plane for example), when computing the fluid area, the known coordinates of the wire were used to compute and subtract the intersecting area. The fluid area per plane was multiplied by the $z$-stack plane spacing to obtain a fluid volume between neighboring planes. Summing the volumes starting from the $z=0$ plane up until the end-plane, and then doubling the sum allowed the drop volume to be calculated. This procedure assumes reflection symmetry of the drop shape across the $z=0$ plane containing the fiber centerline, which is reasonable given the low Bond numbers and small dimensionless drop volumes in the experiment. 

The drop volume, fiber radius, center-line curvature, and fluid contact angle were used as inputs to theoretical calculations for the shape profile which were then compared to the experimental results.

\section{TIRF imaging of TPX2 drops on microtubules}

We polymerized microtubules by incubating unlabeled porcine tubulin (16~$\mu$M), X-rhodamine-labeled porcine tubulin (2~$\mu$M), and biotinylated porcine tubulin (2~$\mu$M) with 1~mM GTP in BRB80 buffer containing 20\% (v/v) glycerol for 90~min at $37^\circ$C. The total reaction volume was 40~$\mu$L. We pelleted the microtubules in an ultracentrifuge at 80,000~rpm for 15~min at $25^\circ$C and resuspended the pellet in 40~$\mu$L of BRB80 containing 20\% (v/v) glycerol and 20~$\mu$M Taxol. We then diluted the microtubule suspension 500-fold in the same Taxol-containing buffer for microscopy.

We functionalized coverslips with a mixture of PEG and biotin-PEG as previously described~\cite{travis2022microtubules} and assembled flow chambers using the functionalized coverslips, glass slides, and double-sided tape. We introduced 20~$\mu$L of $\kappa$-casein (50~$\mu$g/mL) into each chamber, followed by 20~$\mu$L of NeutrAvidin (50~$\mu$g/mL) in Taxol-containing buffer. After a 5~min incubation, we introduced 20~$\mu$L of the diluted microtubule suspension to immobilize the biotinylated microtubules on the coverslip. After a further 5~min incubation, we washed the chamber with 20~$\mu$L of Taxol-containing buffer.

We then introduced 20~$\mu$L of BRB80 containing 300~nM GFP--TPX2, purified as previously described~\cite{setru2021hydrodynamic}. The GFP--TPX2 solution was prepared in BRB80 without added glycerol or Taxol. We performed TIRF microscopy using a Nikon Eclipse Ti2 ring-TIRF microscope equipped with an Apo TIRF 100$\times$ oil-immersion objective (NA = 1.49) and an Andor iXon DU-897 EMCCD camera. X-rhodamine-labeled microtubules and GFP--TPX2 were imaged using the 547~nm and 488~nm TIRF channels, respectively. The image of TPX2 drops on a microtubule shown in Fig.~\ref{fig:examples}d of the main text was acquired at room temperature within 10~min of GFP--TPX2 addition.

\end{document}